\documentclass[letterpaper,journal]{IEEEtran}
\usepackage{amsmath,amsfonts,amssymb,amsthm}
\usepackage{algorithm}
\usepackage{algpseudocode}
\usepackage{array}
\usepackage[caption=false,font=normalsize,labelfont=sf,textfont=sf]{subfig}
\usepackage{textcomp}
\usepackage{stfloats}
\usepackage{url}
\usepackage{verbatim}
\usepackage{graphicx}
\usepackage{cite}
\usepackage{xcolor}
\usepackage{cuted}
\usepackage{enumitem}
\usepackage{float}
\usepackage{booktabs, multirow}
\usepackage{tabularx}

\newtheorem{lemma}{Lemma}
\newtheorem{theorem}{Theorem}
\newtheorem{corollary}{Corollary}
\newtheorem{proposition}{Proposition}

\IfFileExists{math.tex}{
\usepackage{amssymb,amsmath}
\usepackage{xspace}
\usepackage{bm}
\usepackage{bbm}
\usepackage{mathtools}

\let\originalleft\left
\let\originalright\right
\renewcommand{\left}{\mathopen{}\mathclose\bgroup\originalleft}
\renewcommand{\right}{\aftergroup\egroup\originalright}

}{}

\newcommand{\rev}[1]{#1}
\newenvironment{revblock}{\ignorespaces}{}

\begin{document}

\title{Tractable Analysis of Timing-Aware Cooperative Transmission in LEO Direct-to-Handset Systems}

\author{Hyunwoo Lee and Jinkyo Jeong,~\IEEEmembership{Member,~IEEE}
\thanks{H.~Lee is with Samsung Electronics, Suwon 16677, South Korea (e-mail: gksdnrh27@yonsei.ac.kr).

J. Jeong is with the Department of Electronic Engineering, Pukyong National University, Busan 48513, South Korea (e-mail: jjk.jeong@pknu.ac.kr).
(Corresponding author: Jinkyo Jeong)}
}

\maketitle

\begin{abstract} 
Multi-satellite cooperative downlink transmission is essential for broadband direct-to-handset (D2H) services in low Earth orbit (LEO) networks.
However, large propagation-delay differences across satellites can push cooperative signals outside the cyclic prefix (CP) of an orthogonal frequency-division multiplexing (OFDM) symbol, causing asynchronous interference.
This paper addresses this challenge by developing a stochastic-geometry framework that embeds the OFDM CP constraint into multi-LEO cooperative downlink transmission.
We propose a timing-aware $K$-nearest cooperative transmission scheme that admits only satellites whose residual delays fit within the CP.
Based on this scheme, we derive both exact and tractable characterizations of the signal-to-interference-plus-noise ratio (SINR) coverage and ergodic rate.
The tractable analysis yields a closed-form design rule for the CP-to-symbol duration ratio (CP ratio) via the Lambert $W$ function, with link-budget coefficients computed directly from the system configuration.
Monte Carlo simulations confirm the accuracy of the analytical characterizations, and the proposed design rule incurs at most a \rev{$1\%$} rate loss compared to \rev{the optimum of the exact model}.
\end{abstract}

\begin{IEEEkeywords}
Cyclic prefix (CP), direct-to-handset (D2H), low Earth orbit (LEO) satellite, multi-satellite cooperation, orthogonal frequency-division multiplexing (OFDM), stochastic geometry.
\end{IEEEkeywords}

\section{Introduction}\label{sec:Introduction} 
Low Earth orbit (LEO) direct-to-handset (D2H) communications have recently attracted significant attention for extending cellular connectivity beyond terrestrial coverage~\cite{kodheli2021satellite,rinaldi2020survey}.
This trend is reinforced by commercial efforts from operators such as Starlink and AST SpaceMobile, together with the standardization of non-terrestrial networks (NTNs) in the 3rd Generation Partnership Project (3GPP)~\cite{lin2021standards,3gpp38821}.
Although current commercial D2H services largely focus on basic messaging and emergency-oriented connectivity, the long-term trajectory points toward broadband D2H services~\cite{rinaldi2020survey,lin2021standards}.
However, delivering such data rates through a single LEO satellite is challenging given the limited link budget of handheld terminals~\cite{guidotti2019architectures, lee2026tdd}.
As a result, cooperative transmission from multiple satellites is expected to be an essential enabler of future broadband D2H systems.

A fundamental challenge in multi-LEO cooperative downlink transmission is asynchronous interference, which rarely arises in conventional terrestrial cooperative systems~\cite{chen2024asynchronous}.
In terrestrial networks, propagation-delay differences among cooperating transmitters are small enough that the received signals remain within the cyclic prefix (CP) under the standard multiple-input multiple-output orthogonal frequency-division multiplexing (MIMO-OFDM) system~\cite{3gpp38211,kotzsch2010interference,kotzsch2010timing}.
In LEO D2H systems, by contrast, the delay differences across satellites can be large enough that many cooperative signals arrive outside the CP.
In our prior work~\cite{lee2026timing}, we identified that this issue manifests under frequency-domain precoding, in which the transmitted signals for multiple user terminals (UTs) are generated on a common OFDM symbol grid~\cite{3gpp38211} rather than with UT-specific transmission timing.
When the transmission timing is aligned to one UT, every other UT therefore experiences a residual timing offset, so that asynchronous distortion appears not only in the multi-user interference but also within its own desired cooperative signal.
Multi-satellite cooperation must therefore be restricted to satellites whose signals arrive within the CP window.
We refer to such satellites as \emph{CP-compatible}: a cooperative satellite is CP-compatible at a given UT when its residual propagation delay relative to the timing anchor falls inside the CP, so that OFDM subcarrier orthogonality is preserved.

\rev{This restriction was established in~\cite{lee2026timing} for a given deployment.
For system design, key questions remain unanswered: how many of the CP-compatible satellites should cooperate, and how long the CP should then be.
These} questions are intrinsically tied to the constellation geometry, since the number of CP-compatible cooperators and their residual time offsets depend on how satellites are spatially distributed across the visible sky.
Stochastic geometry has become a standard tool for capturing such large-scale dependence in LEO networks~\cite{okati2020downlink,park2023tractable,okati2022nonhomogeneous,choi2025cox}.
However, existing stochastic-geometry analyses of multi-satellite cooperation have so far treated the cooperative set as a purely geometric object without regard to the OFDM CP constraint~\cite{kim2024coverage,lee2025clustered,ru2025follower}, leaving the joint design of the CP ratio and cooperation order unaddressed at the network level.
\rev{This paper answers these questions analytically and derives quantitative design guidelines from the CP-compatibility principle.}\looseness=1

\subsection{Related Work}
\subsubsection{Stochastic Geometry for LEO Networks}
Early stochastic-geometry analyses of LEO networks have focused on single-serving downlink, replacing detailed constellation realizations with spatial point processes on spherical surfaces.
Building on nearest-neighbor and contact-distance distributions for spherical binomial point processes (BPPs)~\cite{talgat2020nearest}, early works characterized downlink coverage and rate for homogeneous BPP and Poisson point process (PPP) satellite models~\cite{okati2020downlink,park2023tractable}.
\rev{This baseline has since been refined with non-homogeneous PPPs~\cite{okati2022nonhomogeneous}, shadowed-Rician fading~\cite{jung2022shadowed}, and orbit-aware models~\cite{choi2025cox,lee2024coverage}, and its fidelity has been evaluated against orbit-based constellation models~\cite{wang2022evaluating}.}
However, \rev{these works} do not extend to the multi-satellite cooperative downlink transmission that is essential for broadband D2H services.

Beyond this single-serving baseline, the analysis of cooperative LEO transmission has also been developed, paralleling stochastic-geometry studies of dynamic coordinated beamforming in terrestrial cellular networks~\cite{lee2015spectral}.
System-level coverage analyses have been developed under various cooperation rules, including user-centric $K$-nearest dynamic clustering of serving satellites~\cite{kim2024coverage}, area-based non-coherent joint transmission over angular cluster regions~\cite{lee2025clustered}, and leader--follower architectures in which follower satellites assist the leader's transmission~\cite{ru2025follower}.
In parallel, design-oriented studies have considered joint hybrid beamforming and user scheduling in multi-satellite cooperative networks~\cite{zhang2024multisatellite}, distributed beamforming for D2H links~\cite{xu2024distributed},\rev{ \cite{abdelsadek2023broadband},} and space-time beamforming for interference mitigation in LEO satellite communications~\cite{yim2025spacetime}\rev{, \cite{yun2026stab}}.
While these works have advanced the analysis and design of multi-satellite cooperative transmission along several directions, none of them explicitly imposes the OFDM CP window as a system-level compatibility constraint on the cooperative set.
By implicitly assuming idealized timing alignment, they leave aside the asynchronous interference that necessarily accompanies multi-LEO cooperation.

\subsubsection{Asynchronous Reception in OFDM Systems}
The impact of inter-transmitter timing offsets has been studied in terrestrial network MIMO/coordinated multi-point (CoMP) OFDM systems~\cite{kotzsch2010interference,kotzsch2010timing}, where timing offsets exceeding the CP can destroy subcarrier orthogonality and induce asynchronous interference.
\rev{Even with perfect timing advance, the signals of cooperating transmitters cannot be aligned at all users simultaneously~\cite{Zhang08_TWC}, and the requirement that all arrivals lie within the CP bounds the region in which cooperation is possible~\cite{Hamza18_TWC}.}
Related issues have resurfaced in cell-free massive MIMO, where geographically separated access points produce non-negligible timing offsets at the UT.
Phase-level asynchrony induced by propagation delays and oscillator phase offsets has been analyzed via rate splitting~\cite{zheng2023asynchronous}, while the CP-violating regime, in which timing offsets exceed the CP and induce inter-carrier interference (ICI) and inter-symbol interference (ISI), has been addressed through per-beam timing-advance hybrid precoding~\cite{xin2025hybrid}, building on the classical OFDM timing and frequency synchronization framework of~\cite{vandebeek1997ml,schmidl1997robust}.
In the LEO context, asynchronous interference in multi-satellite cooperative systems has been studied through link-level coherent-transmission modeling, timing advance, and cooperative beamforming for given deployments~\cite{chen2024asynchronous}.
\rev{Our prior work~\cite{lee2026timing} identified this constraint under the 3GPP transmitter structure and proposed a timing-aware association with coherent transmission from all CP-compatible satellites.
Its analysis gives the average throughput for a fixed number of satellites through the mean number of associated satellites, but does not provide the SINR distribution, the dependence on the cooperation order, or a closed-form CP design.
The scheme of this paper inherits its CP-compatibility principle and integer-symbol dispatch.
Unlike that work, it uses non-coherent joint transmission without carrier-phase coherence among the satellites, limits the cooperation to a prescribed order $K$, and is defined on a random constellation with distance-dependent path loss.
Table~\ref{tab:comparison} compares this paper with the most closely related works.}

\begin{table*}[!t]
\caption{Comparison with the most closely related works (SG: stochastic geometry; JT: joint transmission; NCJT: non-coherent JT; CoBF: coordinated beamforming; SE: spectral efficiency).}
\label{tab:comparison}
\centering
\footnotesize
\setlength{\tabcolsep}{4pt}
\begin{tabular}{@{}>{\raggedright\arraybackslash}p{1.2cm}>{\raggedright\arraybackslash}p{4.0cm}>{\raggedright\arraybackslash}p{3.8cm}>{\raggedright\arraybackslash}p{3.7cm}>{\raggedright\arraybackslash}p{4.2cm}@{}}
\toprule
Work & Cooperation & Timing and CP & Analysis and metrics & Design result \\
\midrule
\cite{kim2024coverage} & CoBF, $K$ nearest satellites & Not considered & SG; coverage & Cluster size (numerical) \\
\cite{lee2025clustered} & NCJT, cluster area & Not considered & SG; coverage bounds & None \\
\cite{tanbourgi2014tractable} & NCJT, cluster of base stations & CP assumed sufficient & SG; SINR distribution, SE & Cluster size (numerical) \\
\cite{lee2026timing} & Coherent JT, all CP-compatible & ICI/ISI signal model & Mean values; throughput & CP condition (search) \\
This work & NCJT, $K$ nearest CP-compatible & Embedded in the point process & SG; coverage, ergodic rate & Closed-form CP ratio, guidelines \\
\bottomrule
\end{tabular}
\end{table*}

\subsection{Contributions} 
To the best of our knowledge, this is the first stochastic-geometry framework to explicitly embed the OFDM CP constraint into multi-LEO cooperative downlink transmission.

\begin{itemize}
    \item \textbf{Timing-aware cooperative scheme.}
    We propose a user-centric $K$-nearest cooperative scheme in which the typical UT is jointly served by the $K$ nearest CP-compatible satellites.
    Within this framework, we derive exact single-integral characterizations of the SINR coverage and ergodic rate.

    \item \textbf{Tractable characterization.}
    The exact characterization is rigorous, but the periodic CP-compatibility structure of the cooperative process precludes a closed-form parameter dependence.
    We approximate this periodic structure by its average occupancy, yielding tractable coverage and ergodic-rate characterizations with closed-form kernels, in which the CP ratio (CP-to-symbol duration ratio), satellite density, and cooperation order appear explicitly.
    Monte Carlo simulations confirm the accuracy of both characterizations.
    
    \item \textbf{Closed-form CP design rule.}
    Building on the tractable characterization, we obtain a closed-form expression for the rate-optimal CP ratio via the Lambert $W$ function, with all link-budget coefficients computed directly from the system configuration.
    The resulting design rule is weakly sensitive to satellite density, \rev{saturates once the cooperation order exceeds the number of CP-compatible satellites, and closely tracks the rate-optimal CP ratio of the exact model.
    It leads to design guidelines on the CP ratio and the cooperation order.}
\end{itemize}

\section{System Model}
\label{sec:system_model}
In this section, we establish the geometric and timing model for the multi-LEO D2H downlink.
\rev{We consider broadband D2H service in the S band, where an omnidirectional handset antenna cannot reject the signals of the other satellites.
The scheme targets constellations in which a UT sees twenty or more satellites, i.e., about $1000$ or more at an altitude of $600$~km.
The satellites need a common symbol timing and a few milliseconds of buffering, but no carrier-phase coherence.}

\subsection{Visible Satellite Geometry}\label{subsec:visible_geom}

\begin{figure}[!t]
    \centering
    \includegraphics[width=0.85\columnwidth]{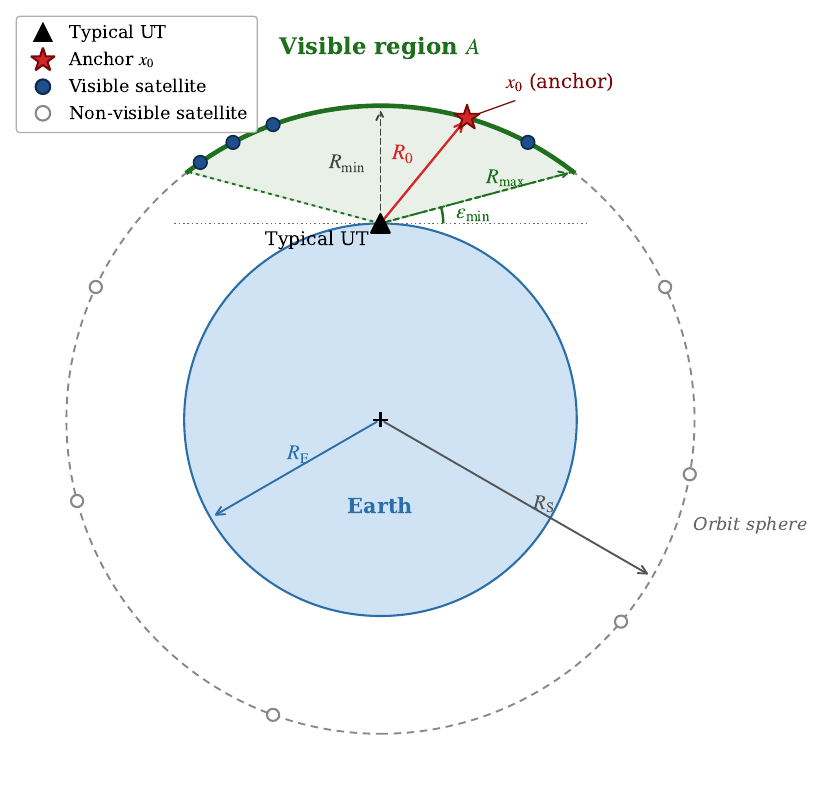}
    \vspace{-8mm}
    \caption{System geometry of the multi-LEO D2H downlink. The typical UT can be served only by satellites within the visible region $A$ on the orbit sphere, determined by $\epsilon_{\min}$. The timing anchor $x_0$ is the nearest visible satellite, at slant distance $R_0$.}
\label{fig:geometry}
\end{figure}

As shown in Fig.~\ref{fig:geometry}, satellites are modeled as a homogeneous spherical Poisson point process (SPPP) $\Phi$ with density $\lambda$ on a sphere \rev{$S_{R_{\mathrm S}}^2$} of radius $R_{\mathrm S}$, while UTs lie on the Earth surface of radius $R_{\mathrm E}<R_{\mathrm S}$.
By rotation invariance, we focus on a typical UT, and denote by $d(x)$ the slant distance to a satellite $x\in\Phi$.

A satellite is visible if its elevation angle at the typical UT is at least the minimum elevation angle $\epsilon_{\min}$, defining the visible region
\begin{equation}
    A=\left\{x\in S_{R_{\mathrm S}}^2 : d(x)\le R_{\max}\right\},
\end{equation}
where $R_{\min}=R_{\mathrm S}-R_{\mathrm E}$ and $R_{\max}=\sqrt{R_{\mathrm S}^2-R_{\mathrm E}^2\cos^2\epsilon_{\min}}-R_{\mathrm E}\sin\epsilon_{\min}$.
The set $A$ is a spherical cap of area $|A|=\pi(R_{\mathrm S}/R_{\mathrm E})(R_{\max}^2-R_{\min}^2)$, and \rev{the number of visible satellites is} $\Phi(A)\sim\mathrm{Poisson}(\lambda|A|)$.
Conditioned on $\Phi(A)>0$, we define the timing anchor as the nearest visible satellite:
\begin{equation}\label{eq:anchor_def}
    x_0=\arg\min_{x\in\Phi\cap A} d(x), \qquad R_0=d(x_0).
\end{equation}
This anchor serves as the reference satellite for the cooperative scheme of the next subsection.
For $u\in[R_{\min},R_{\max}]$, the visible subregion within distance $u$ is $A_u:=\{x\in A : d(x)\le u\}$ with $|A_u|=\pi(R_{\mathrm S}/R_{\mathrm E})(u^2-R_{\min}^2)$.

\subsection{Timing-Compatible Satellite Set}\label{subsec:timing_compatible_set}
We restrict cooperative transmission to satellites whose propagation delays relative to a timing anchor fit within the CP, so feasibility is determined jointly by visibility and CP compatibility.
Consider an OFDM symbol of useful duration $T_u$, CP duration $T_{\mathrm{CP}}$, and total duration $T_{\mathrm{sym}}=T_u+T_{\mathrm{CP}}$, with corresponding distance-domain parameters $D:=cT_{\mathrm{sym}}$ and $C:=cT_{\mathrm{CP}}$ ($c$: speed of light).

\begin{revblock}
Each satellite serves many UTs on a common OFDM grid: the signals of all UTs are multiplexed in the frequency domain and pass through a single inverse fast Fourier transform (IFFT) and CP insertion~\cite{3gpp38211}.
A satellite can shift this common symbol timing, but the shift applies to every UT it serves.
It therefore cannot align its signal with that of another satellite at one UT without misaligning it at the others~\cite{Zhang08_TWC}.

A satellite can, however, change the OFDM symbol in which the data of each UT are placed, which is a resource-mapping operation and leaves the symbol boundaries untouched.
We refer to it as \emph{integer-symbol dispatch}.
Conditioned on $R_0=r$, a satellite at slant distance $d$ places the data and the reference signals of the UT $\lfloor (d-r)/D\rfloor$ symbol intervals earlier than the anchor.
The remaining offset $\mathrm{mod}(d-r,\,D)/c$ cannot be removed without a separate OFDM modulation for each UT~\cite{Wang26_JSAC} and must be absorbed by the CP.

The dispatch requires the satellite ephemeris and the UT position, which are already used for timing advance in 3GPP New Radio (NR) NTN~\cite{3gpp38821,sultan2022downlink} and for beam tracking~\cite{lee2026beamtracking}, and a common symbol timing among the satellites.
The data must be available at the farthest cooperating satellite up to $\lfloor (R_{\max}-R_{\min})/D\rfloor$ symbol intervals in advance, i.e., about $4.4$~ms for the parameters of Section~\ref{sec:numerical}.
The offsets and the cooperative set are UT-specific, as illustrated in Table~\ref{tab:dispatch_example}.
The UT determines them from the geometry and reports them, so no channel state information is exchanged among the satellites.
UTs multiplexed in frequency need no guard symbols, since only the starting symbol of each allocation differs across satellites.
UTs multiplexed in time on the same subcarriers of a beam must be separated by guard symbols, since the signals for one UT are not aligned at another.
By the triangle inequality, $\lceil 2\Delta/D\rceil$ symbols suffice for UTs a distance $\Delta$ apart.
This scheduling loss is outside the scope of the typical-UT analysis.
Timing errors and satellite motion are covered by a guard $d_{\mathrm g}$ at both edges of the CP window, which reduces the effective CP ratio by $2d_{\mathrm g}/D$.
Lengthening the CP by the same amount costs about $1\%$ of the net rate per $100$~m.
The timing accuracy required of a UT in NR NTN is $\pm 0.94~\mu$s~\cite{3gpp38133}, i.e., about $280$~m, and the differential range of two satellites drifts by at most about $15$~m per millisecond.
A guard of $300$~m thus covers this accuracy at a cost of about $3\%$ of the net~rate.

The Doppler shift is pre-compensated by each satellite at the beam level, and the phase progression of the residual Doppler shift across OFDM symbols is compensated per UT by a per-symbol phase rotation of its resource elements~\cite{lee2026timing,Zhu26_arXiv}.
The phase rotation within a symbol remains and causes ICI of about $(\pi\nu)^2/3$ of the link power~\cite{TCOM95_CFO}, where $\nu$ is the residual frequency offset normalized by the subcarrier spacing.
For a beam diameter of $50$~km at an altitude of $600$~km, the residual is at most about $1$~ppm~\cite{3gpp38821}, which gives $\nu\approx 0.13$ at $2$~GHz with a $15$-kHz subcarrier spacing and an ICI of about $6\%$ of the link power.
This ICI is not included in the analysis.
\end{revblock}

\begin{table}[!t]
\caption{Integer-symbol dispatch for two UTs and three satellites ($D=21.4$~km, $C=0.1D$).}
\label{tab:dispatch_example}
\centering
\footnotesize
\renewcommand{\arraystretch}{1.15}
\begin{tabular}{@{}llrll@{}}
\toprule
UT & Satellite & $d$ [km] & $d-r$ & Symbol index \\
\midrule
$u$ & A (anchor) & $610.0$ & -- & $q$ \\
    & B & $742.3$ & $6D+3.9$~km & not used (outside CP) \\
    & C & $911.0$ & $14D+1.4$~km & $q-14$ \\
\midrule
$v$ & A (anchor) & $612.5$ & -- & $q$ \\
    & B & $721.4$ & $5D+1.9$~km & $q-5$ \\
    & C & $930.0$ & $14D+17.9$~km & not used (outside CP) \\
\bottomrule
\end{tabular}
\end{table}

Under this \rev{dispatch}, the UT \rev{aligns its receive timing to} the anchor, so the anchor signal is within the CP window by construction.
For any other visible satellite $x$ with $d(x)\ge r$, the integer-symbol dispatch leaves a residual offset $\mathrm{mod}(d(x)-r,\,D)/c$ at the receiver.
OFDM subcarrier orthogonality is preserved iff this residual lies within $T_{\mathrm{CP}}$, motivating the CP-compatibility indicator
\begin{equation}
    \chi_{\mathrm{CP}}(t \mid r) = \mathbf{1}\!\left\{ \mathrm{mod}(t-r,\, D) \le C \right\}, \qquad r \le t \le R_{\max},
\end{equation}
illustrated in Fig.~\ref{fig:cp_compat}.
When the residual offset lies within the CP, it induces only a deterministic subcarrier-dependent phase rotation after fast Fourier transform (FFT) demodulation, \rev{on which} the power-domain signal model adopted below \rev{relies}.
The CP-compatible set conditioned on $R_0=r$ is then
\begin{equation}
    A_{\mathrm{CP}}(r) = \left\{ x \in A : \chi_{\mathrm{CP}}(d(x) \mid r) = 1 \right\}.
\end{equation}
\rev{It consists of concentric rings around the UT.}

\section{Timing-Aware Cooperative Transmission}
\label{sec:coop_rule}

We now formalize the timing-aware cooperative transmission model.
Conditioned on the anchor distance $R_0=r$, the typical UT is served by the timing anchor together with up to $K-1$ additional CP-compatible satellites, while the remaining visible satellites act as interferers.

\subsection{K-Nearest CP-Compatible Cooperative Scheme}

Visibility alone does not guarantee that a satellite can participate in cooperative transmission under the OFDM timing constraint, so the candidate serving satellites are further restricted to the CP-compatible set.
Conditioned on the anchor distance $R_0=r$, let $A_{\mathrm{CP}}^{+}(r)=A_{\mathrm{CP}}(r)\cap(A\setminus A_r)$ denote the additional CP-compatible region beyond the anchor.
The cooperative serving set is then
\begin{equation}
    \begin{aligned}
        \Phi_{s}^{\mathrm{exact}}(r) &= \{x_0\} \cup \mathcal{N}_{n(r)}\!\left(\Phi\cap A_{\mathrm{CP}}^{+}(r)\right), \\
        n(r) &= \min\!\left\{K-1,\,\left|\Phi\cap A_{\mathrm{CP}}^{+}(r)\right|\right\},
    \end{aligned}
\end{equation}
where $\mathcal{N}_{n}(\Phi)$ denotes the set of the nearest $n$ satellites in $\Phi$ with $\mathcal{N}_{0}(\Phi)=\emptyset$.
The typical UT is therefore served by the timing anchor together with at most $K-1$ nearby CP-compatible satellites\rev{, referred to as helpers}.
The CP constraint screens for timing compatibility, and the cap $K$ keeps the cooperation size operationally bounded as the satellite density grows.

\begin{figure}[t]
    \centering
    \includegraphics[width=\columnwidth]{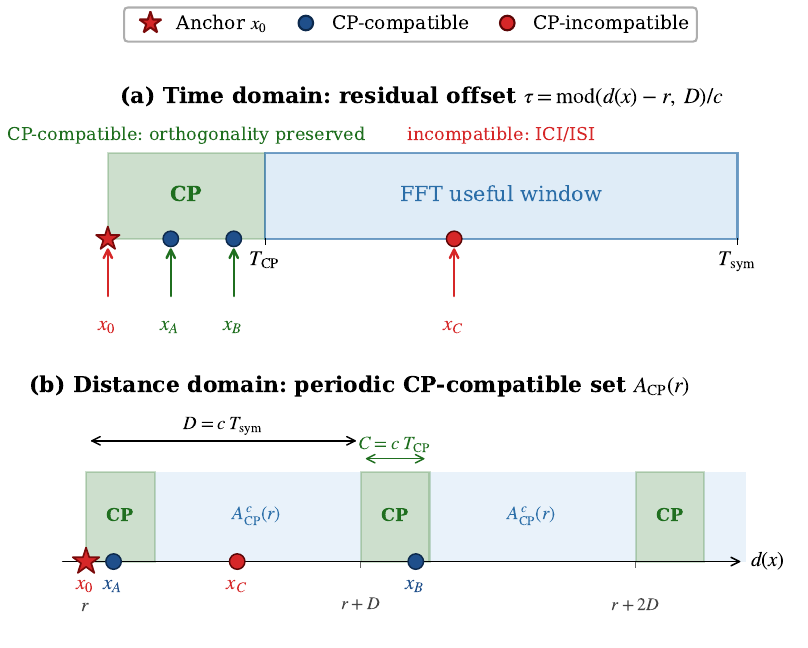}
    \caption{OFDM CP-compatibility in (a) the time domain and (b) the distance domain. After integer-symbol dispatch, a cooperative satellite at slant distance $d(x)$ has residual offset $\tau = \mathrm{mod}(d(x)-r, D)/c$ and is CP-compatible iff $\tau \le T_{\mathrm{CP}}$, yielding the periodic distance bands $A_{\mathrm{CP}}(r)$.}
\label{fig:cp_compat}
\end{figure}

The anchor is fixed to the nearest visible satellite as in~\eqref{eq:anchor_def} for two reasons.
First, this choice maximizes the anchor-link budget, which is the dominant link-budget contribution to the conditional SNR.
Second, the residual delay $\mathrm{mod}(d(x)-r,D)\rev{/c}$ becomes a strictly non-negative excess delay, so that the one-sided CP-compatibility condition applies cleanly.
We leave to future work the more general anchor selection that jointly trades anchor-link budget for CP-compatible helper count.

\subsection{Order-Statistic Representation of the Exact Rule}

Conditioned on $R_0=r$, let $V_e(t \mid r)=\left|A_{\mathrm{CP}}^{+}(r)\cap A_t\right|$ for $t\in[r,R_{\max}]$ denote the cumulative area of the additional CP-compatible region within distance $t$.
Since the satellites are distributed according to a homogeneous SPPP, the corresponding mean measure is $\Lambda_r(t)=\lambda V_e(t \mid r)$, and the total mean number of additional CP-compatible satellites is $\mu_r=\Lambda_r(R_{\max})$.

For $K\ge 2$, let $T_{K-1}(r)$ denote the distance from the typical UT to the $(K-1)$th nearest additional CP-compatible satellite in $\Phi\cap A_{\mathrm{CP}}^{+}(r)$, with the convention that $T_{K-1}(r)=\infty$ whenever $\left|\Phi\cap A_{\mathrm{CP}}^{+}(r)\right|<K-1$.
\rev{If fewer than $K-1$ additional CP-compatible satellites are visible, all of them are selected.
Otherwise,} exactly the $K-1$ nearest additional CP-compatible satellites are selected, whereas the remaining CP-compatible satellites act as interferers.
This representation preserves the hard-$K$ cooperation rule by separating desired and interfering CP-compatible satellites through the random boundary $T_{K-1}(r)$ rather than a deterministic cutoff, which is essential for the exact analysis in Section~\ref{sec:exact_char}.

\subsection{Normalized Signal Model Under the Exact Rule}

Under the cooperative serving rule, the typical UT is served by the timing anchor together with the additional satellites in $\Phi_{s}^{\mathrm{exact}}(r)\setminus\{x_0\}$, while all remaining visible satellites act as interferers.
Conditioned on $R_0=r$, the CP-incompatible visible region is $A_{\mathrm{CP}}^{c}(r)=(A\setminus A_r)\setminus A_{\mathrm{CP}}^{+}(r)$\rev{, which lies between the CP-compatible bands in Fig.~\ref{fig:cp_compat}(b) and contains the satellites that are farther than the anchor and not CP-compatible}.
We assign effective antenna gains $G_s$ and $G_i$ to the cooperative and interfering links with $G_s\ge G_i$.
All satellites transmit with common power $P$, the receiver noise power is $\sigma^2$, and $\alpha>0$ is the path-loss exponent.
The fading powers $H_{x_0}$ and $\{H_x\}$ are i.i.d.\ unit-mean Nakagami-$m$.

We adopt the non-coherent joint-transmission (NCJT) \rev{model of}~\cite{tanbourgi2014tractable,lee2025clustered}, in which the cooperating satellites transmit the same coded symbol on the same time--frequency resource without inter-satellite phase pre-alignment\rev{, and the UT matches its receiver to the composite channel.
The single-antenna UT uses a single FFT window aligned to the anchor, estimates the composite channel from UT-specific reference signals, and applies no per-satellite processing.
As shown in~\cite[Appendix~A]{tanbourgi2014tractable}, this model relies on the CP absorbing the timing offsets among the transmitters, so that the offsets appear only as subcarrier-dependent phase rotations.
Since the residual delays of the cooperative links differ, their cross terms rotate across subcarriers and average out over the allocation in each realization, provided that the allocation is much wider than the inverse of the delay differences.
Each CP-compatible cooperative link then contributes the useful power}
\begin{equation}
    P_x = P\,G_s\,H_x\,d(x)^{-\alpha}, \qquad x\in\Phi_s^{\mathrm{exact}}(r),
    \label{eq:per_sat_obs}
\end{equation}
\rev{on average over the allocated subcarriers.
In LEO D2H systems, the CP generally does not cover the inter-satellite delay differences, and the cooperative set is therefore restricted to CP-compatible satellites.}

For notational convenience, define the normalized desired signal and interference powers as
\begin{equation}
    \bar S^{(K)}(r) = H_{x_0}r^{-\alpha} + \sum_{x\in\Phi_{s}^{\mathrm{exact}}(r)\setminus\{x_0\}} H_x\,d(x)^{-\alpha},
    \label{eq:Sbar_def}
\end{equation}
\begin{equation}
    \bar I^{(K)}(r) = \sum_{x\in(\Phi\cap A)\setminus \Phi_{s}^{\mathrm{exact}}(r)} H_x\,d(x)^{-\alpha}.
    \label{eq:Ibar_def}
\end{equation}
\rev{The CP constraint is imposed on the cooperative links only, since a cooperative signal that arrives outside the CP carries the desired symbol and turns into self-induced ICI/ISI.
In contrast, the satellites outside the serving set transmit data for other UTs on the same resources, so their signals are independent of the desired symbol.
For such signals, a timing offset only redistributes the received power among subcarriers and adjacent symbols and does not change its average per subcarrier.
The interference is therefore represented by its received power with an effective non-serving gain $G_i$, i.e., the average gain of the interfering beams toward the UT.}
The SINR at the typical UT is then
\begin{equation}
    \mathrm{SINR}^{(K)}(r) = \frac{\bar S^{(K)}(r)}{\bar G\,\bar I^{(K)}(r)+\bar\sigma^2}.
    \label{eq:SINR_def}
\end{equation}
\rev{As in~\cite[footnote~1]{tanbourgi2014tractable}, \eqref{eq:SINR_def} is the SINR averaged over the allocated subcarriers rather than the SINR on a single resource element.}
Writing the physical large-scale loss as $L_{\mathrm{phys}}(d)=L_{\mathrm{ref}}(d/d_{\mathrm{ref}})^{\alpha}$, the normalized noise term in~\eqref{eq:SINR_def} is
\begin{equation}
    \bar\sigma^{2}
    \;=\;
    \frac{\sigma^{2}\,L_{\mathrm{ref}}}{P\,G_s\,G_{\mathrm{UT}}\,d_{\mathrm{ref}}^{\,\alpha}},
    \label{eq:sigmabar_explicit}
\end{equation}
with $\sigma^{2}=N_0\,W\,F$ including the receiver noise figure $F$ \rev{($N_0$: noise power spectral density; $W$: bandwidth)}, $G_{\mathrm{UT}}$ the UT antenna gain, and $L_{\mathrm{ref}}/d_{\mathrm{ref}}^{2}=(4\pi f_c/c)^{2}$ \rev{($f_c$: carrier frequency)} for the baseline free-space normalization at $\alpha=2$.
Under this normalization, the factors $d(x)^{-\alpha}$ in~\eqref{eq:Sbar_def}--\eqref{eq:Ibar_def} carry only the distance-dependent path loss, and the normalized interference-gain ratio reduces to $\bar G=G_i/G_s$ since the common reference coefficient and UT antenna gain cancel between serving and interfering links.
\rev{The value $\bar G=-20$~dB used in Section~\ref{sec:numerical} is representative of the side lobes of the circular-aperture satellite antenna pattern in~\cite{3gpp38811}, whose first two side lobes are $17.6$ and $23.8$~dB below the main lobe.
For $\alpha\neq 2$, we set $d_{\mathrm{ref}}=R_{\min}$, so that the SNR of a satellite at the zenith is the same for all path-loss exponents.}

\section{Exact Coverage and Rate Characterization} 
\label{sec:exact_char}
We first establish characterizations of the SINR coverage probability and ergodic rate that are \emph{exact} under the proposed cooperative scheme and the SPPP visible-satellite model.
These characterizations preserve the random cooperation boundary induced by the order statistics of the CP-compatible process and serve as the reference for the tractable expressions of Section~\ref{sec:tractable_char}.

\subsection{Anchor and Helper Statistics}\label{subsec:stat_props}

With \rev{the visibility probability} $p_{\mathrm{vis}}=1-e^{-\lambda|A|}$ and $|A_r|=\pi(R_{\mathrm S}/R_{\mathrm E})(r^2-R_{\min}^2)$, the void probability of $A_r$ conditioned on $\Phi(A)>0$ yields the anchor-distance PDF
\begin{equation}
    f_{R_0 \mid \Phi(A)>0}(r) 
    = \frac{2\pi\lambda \tfrac{R_{\mathrm S}}{R_{\mathrm E}}\,r\,\exp\!\left(-\lambda\pi \tfrac{R_{\mathrm S}}{R_{\mathrm E}}(r^2-R_{\min}^2)\right)}{1-\exp(-\lambda|A|)}
    \label{eq:anchor_pdf}
\end{equation}
for $R_{\min}\le r\le R_{\max}$.
Conditioned on $R_0=r$, the additional CP-compatible satellites form a radial non-homogeneous Poisson process on $[r,R_{\max}]$ with intensity $\ell_r(t)=\frac{2\pi\lambda R_{\mathrm S}}{R_{\mathrm E}}\chi_{\mathrm{CP}}(t\mid r)\,t$ and cumulative measure $\Lambda_r(t)$.
The total count therefore satisfies $N_e(r)\sim\mathrm{Poisson}(\mu_r)$ with $\mu_r=\Lambda_r(R_{\max})$.
The standard order-statistic argument for non-homogeneous PPPs then gives the $(K-1)$th-helper density
\begin{equation}
    f_{T_{K-1}\mid r}(t) 
    = 
    \frac{e^{-\Lambda_r(t)}\Lambda_r(t)^{K-2}}{(K-2)!}\,
    \ell_r(t), 
    \quad r\le t\le R_{\max}, 
    \label{eq:Tk_density}
\end{equation}
with point mass $\sum_{n=0}^{K-2}e^{-\mu_r}\mu_r^n/n!$ at $\infty$.

\subsection{Exact Conditional Joint Transform}

The random cooperation boundary induced by $T_{K-1}(r)$ couples desired signal and interference, requiring a joint transform $\mathcal{J}^{(K)}_r(u,v):=\mathbb{E}[e^{-u\bar S^{(K)}(r)-v\bar I^{(K)}(r)}\mid R_0=r,\Phi(A)>0]$ for $\Re(u),\Re(v)\ge 0$.
With the fading kernel $Q_m(s,t):=(1+st^{-\alpha}/m)^{-m}$ and $g_m(s,t):=1-Q_m(s,t)$, define $\Xi_r(u):=\mu_r^{-1}\int_r^{R_{\max}}Q_m(u,t)\,d\Lambda_r(t)$ and $\Xi_r(u;t):=\Lambda_r(t)^{-1}\int_r^t Q_m(u,s)\,d\Lambda_r(s)$, with the convention $\Xi=1$ when the underlying measure vanishes.
The transform of the CP-incompatible visible interference is
\begin{equation}
    \begin{aligned}
        \mathcal{L}_{\mathrm{cp}^{c}\mid r}(v)
        &=
        \exp\!\Biggl(
        -\frac{2\pi\lambda R_{\mathrm S}}{R_{\mathrm E}} \\
        &\qquad\times
        \int_r^{R_{\max}}
        \bigl(1-\chi_{\mathrm{CP}}(t\mid r)\bigr)
        g_m(v,t)\,t\,dt
        \Biggr).
    \end{aligned}
\end{equation}

\begin{lemma}[Exact conditional joint transform]
    \label{lem:exact_joint_transform}
    For $\Re(u),\Re(v)\ge 0$, the conditional joint transform admits the following two cases.

    \emph{(i) Anchor-only ($K=1$):}
    \begin{equation}
        \mathcal{J}^{(1)}_r(u,v) = Q_m(u,r)\,\exp\!\left(-\frac{2\pi\lambda R_{\mathrm S}}{R_{\mathrm E}}\int_r^{R_{\max}} g_m(v,t)\,t\,dt\right),
        \label{eq:joint_K1}
    \end{equation}
    where the exponential factor results from applying the probability generating functional (PGFL) to the entire visible interference field beyond the anchor.

    \emph{(ii) Cooperative ($K\ge 2$):}
    \begin{equation}
        \begin{aligned}
            \mathcal{J}^{(K)}_r(u,v) &= Q_m(u,r)\,\mathcal{L}_{\mathrm{cp}^{c}\mid r}(v) \Bigg[\sum_{n=0}^{K-2}\frac{e^{-\mu_r}\mu_r^n}{n!}\Xi_r(u)^n \\
            &\quad+ \int_r^{R_{\max}} f_{T_{K-1}\mid r}(t)\,Q_m(u,t)\,\Xi_r(u;t)^{K-2}\\
            &\qquad\quad \times e^{-\int_t^{R_{\max}}g_m(v,s)\,d\Lambda_r(s)}\,dt\Bigg].
        \end{aligned}
        \label{eq:joint_Kge2}
    \end{equation}
\end{lemma}

\begin{IEEEproof}See Appendix~\ref{app:proof_lem_exact_joint_transform}.\end{IEEEproof}

\subsection{Exact Coverage Probability}

Applying Gil-Pelaez inversion to the conditional joint transform in Lemma~\ref{lem:exact_joint_transform} yields the SINR coverage probability.

\begin{theorem}[Exact SINR coverage]
    \label{thm:exact_coverage}
    Conditioned on $R_0=r$, the SINR coverage probability \rev{for a threshold $\gamma$} is
    \begin{equation}
        P_{\mathrm{cov}}^{(K)}(\gamma\mid r) = \tfrac{1}{2} + \tfrac{1}{\pi}\int_0^\infty \Im\!\left\{\tfrac{e^{-j\omega\gamma\bar\sigma^2}}{\omega}\,\mathcal{J}^{(K)}_r(-j\omega, j\gamma\bar G\omega)\right\}d\omega.
    \end{equation}
    The unconditional coverage probability is $P_{\mathrm{cov}}^{(K)}(\gamma) = p_{\mathrm{vis}}\int_{R_{\min}}^{R_{\max}} P_{\mathrm{cov}}^{(K)}(\gamma\mid r)\,f_{R_0\mid\Phi(A)>0}(r)\,dr$.
\end{theorem}

\begin{IEEEproof}
Define $Z_K(r):=\bar S^{(K)}(r)-\gamma\bar G\,\bar I^{(K)}(r)$, so that $\{\mathrm{SINR}^{(K)}(r)\ge\gamma\}=\{Z_K(r)\ge\gamma\bar\sigma^2\}$ and $\varphi_{Z_K\mid r}(\omega)=\mathcal{J}^{(K)}_r(-j\omega,j\gamma\bar G\omega)$.
Gil-Pelaez inversion~\cite{gilpelaez1951} gives the conditional expression, and averaging over $f_{R_0\mid\Phi(A)>0}$ with the visibility prefactor $p_{\mathrm{vis}}$ yields the unconditional one.
\end{IEEEproof}

Although Lemma~\ref{lem:exact_joint_transform} is stated in the Laplace domain, the same expression is used at imaginary arguments in Theorem~\ref{thm:exact_coverage} by analytic continuation of $Q_m(s,t)$, with the principal branch taken for non-integer $m$.
The expressions remain valid for any Nakagami parameter $m > 0$.
For $K=1$, substituting~\eqref{eq:joint_K1} into Theorem~\ref{thm:exact_coverage} recovers the single-serving anchor-based coverage probability with the entire visible field $\Phi\cap(A\setminus A_r)$ acting as interferers, consistent with the tractable counterpart in Lemma~\ref{lem:tractable_joint_transform}.

\subsection{Exact Ergodic Rate}

The same conditional joint transform yields the ergodic rate via the standard $\ln(1+S/Q)$ identity.
\rev{Following~\cite{tanbourgi2014tractable}, the spectral efficiency is evaluated as $\log_2(1+\mathrm{SINR})$ with the SINR in~\eqref{eq:SINR_def}.
This value upper-bounds the achievable rate, i.e., the average of the per-subcarrier rates, because the per-subcarrier SINR varies around~\eqref{eq:SINR_def}.
The two SINRs are compared at the OFDM level in Section~\ref{sec:numerical}.}

\begin{corollary}[Exact ergodic spectral efficiency]
    \label{cor:exact_rate}
    Conditioned on $R_0=r$,
    \begin{equation}
        \bar{\mathcal R}^{(K)}(r) = \frac{1}{\ln 2}\int_0^\infty \frac{e^{-z\bar\sigma^2}}{z}\Bigl[\mathcal{J}^{(K)}_r(0,\bar G z) - \mathcal{J}^{(K)}_r(z,\bar G z)\Bigr]dz, \label{eq:exact_ergodic_rate}
    \end{equation}
    and $\bar{\mathcal R}^{(K)} = p_{\mathrm{vis}}\int_{R_{\min}}^{R_{\max}}\bar{\mathcal R}^{(K)}(r)\,f_{R_0\mid\Phi(A)>0}(r)\,dr$.
\end{corollary}

\begin{IEEEproof}
Apply the identity $\ln(1+S/Q)=\int_0^\infty z^{-1}e^{-zQ}(1-e^{-zS})\,dz$~\cite{hamdi2010useful} with $S=\bar S^{(K)}(r)$ and $Q=\bar G\,\bar I^{(K)}(r)+\bar\sigma^2$, and exchange expectation and integration via Tonelli.
The inner expectations reduce to $\mathcal{J}^{(K)}_r(0,\bar G z)$ and $\mathcal{J}^{(K)}_r(z,\bar G z)$, and averaging over $f_{R_0\mid\Phi(A)>0}$ with $p_{\mathrm{vis}}$ closes the argument.
\end{IEEEproof}

The corresponding bit/s rate is $W\bar{\mathcal R}^{(K)}$.
The expressions still inherit the periodic CP-compatibility structure, which motivates the tractable analysis developed next.

\section{Tractable Characterization and Closed-Form CP Design Rule}
\label{sec:tractable_char}

The exact analysis of the previous section preserves the periodic CP-compatibility structure of $A_{\mathrm{CP}}(r)$ through disjoint distance bands.
This structure obscures how the CP ratio, satellite density, and cooperation order jointly affect performance, and provides little direct guidance for the most practical design question: \emph{how should the CP ratio be chosen for a given target cooperation order and satellite density?}
To expose this dependence, we replace the periodic CP indicator by its average occupancy and derive the corresponding tractable coverage and rate.
\rev{An} effective-rate surrogate of these tractable expressions then yields a closed-form CP design rule, which is the main result of this section.

\subsection{Duty-Cycle Approximation of the CP-Compatible Set}
\label{subsec:duty_cycle}
Define the CP ratio $\beta:=C/D=T_{\mathrm{CP}}/T_{\mathrm{sym}}\in(0,1)$.
\rev{The indicator $\chi_{\mathrm{CP}}(t\mid r)$ is periodic with period $D$ and active over a fraction $\beta$ of each period, as shown in Fig.~\ref{fig:cp_compat}(b).
We therefore adopt the following approximation.}

\rev{\emph{(A1) Duty-cycle approximation:} The periodic indicator $\chi_{\mathrm{CP}}(t\mid r)$ is replaced by its average $\beta$, so that the additional CP-compatible satellites form an independently thinned PPP of density $\beta\lambda$ on $A\setminus A_r$.}

\rev{Approximation~(A1) is accurate because the symbol distance $D$ is much smaller than the range of slant distances $R_{\max}-R_{\min}$, i.e., $21$~km compared with $1330$~km for the parameters of Section~\ref{sec:numerical}.
The radial kernels in the coverage and rate expressions therefore vary slowly over one period.
It becomes less accurate when only a few CP periods fit inside $[r,R_{\max}]$.
Section~\ref{sec:numerical} shows that the resulting error is small, e.g., less than $0.004$ in the coverage probability.}

\rev{A tilde marks the counterpart of a quantity under (A1).}
With $a_\beta:=\beta\lambda\pi R_{\mathrm S}/R_{\mathrm E}$,
\begin{equation}
    \begin{aligned}
        \widetilde\Lambda_r(t) &= a_\beta(t^2-r^2), \quad \widetilde\mu_r = a_\beta(R_{\max}^2-r^2), \\
        \widetilde f_{T_{K-1}\mid r}(t) &= \frac{2a_\beta^{K-1}}{(K-2)!}\,t(t^2-r^2)^{K-2}e^{-a_\beta(t^2-r^2)},
    \end{aligned}
    \label{eq:tilde_Lambda_mu}
\end{equation}
for $t\in[r,R_{\max}]$, with point mass $\sum_{n=0}^{K-2}e^{-\widetilde\mu_r}\widetilde\mu_r^n/n!$ at $\infty$.

\subsection{Tractable Conditional Joint Transform}

Under (A1), the periodic CP-compatibility structure is replaced by a homogeneous average occupancy over $A\setminus A_r$, which yields a tractable counterpart of the exact conditional joint transform.
To simplify the resulting expressions, define the kernels
\begin{equation}
    \Psi_m(s;a,b)
    =
    \frac{2\pi R_{\mathrm S}}{R_{\mathrm E}}
    \int_a^b g_m(s,t)\,t\,dt,
\end{equation}
and
\begin{equation}
    \Omega_m(s;a,b)
    =
    \frac{2}{b^2-a^2}
    \int_a^b Q_m(s,t)\,t\,dt,
    \qquad a<b.
\end{equation}

\begin{lemma}[Tractable conditional joint transform]
    \label{lem:tractable_joint_transform}
    For $K\ge 2$ and $\Re(u),\Re(v)\ge 0$, under (A1) the conditional joint transform is
    \begin{equation}
        \begin{aligned}
            \widetilde{\mathcal J}^{(K)}_r(u,v) &= Q_m(u,r)\,e^{-(1-\beta)\lambda\Psi_m(v;r,R_{\max})} \\
            &\quad\times \Bigg[\sum_{n=0}^{K-2}\frac{e^{-\widetilde\mu_r}\widetilde\mu_r^n}{n!}\Omega_m(u;r,R_{\max})^n \\
            &\quad+ \int_r^{R_{\max}}\widetilde f_{T_{K-1}\mid r}(t)\,Q_m(u,t)\,\Omega_m(u;r,t)^{K-2} \\
            &\qquad\quad\times e^{-\beta\lambda\Psi_m(v;t,R_{\max})}\,dt\Bigg],
        \end{aligned}
    \end{equation}
    reducing to $\widetilde{\mathcal J}^{(1)}_r(u,v)=Q_m(u,r)\,e^{-\lambda\Psi_m(v;r,R_{\max})}$ for $K=1$, which coincides with the exact $K=1$ form~\eqref{eq:joint_K1} since no thinning is involved when no helpers are selected.
\end{lemma}

\begin{IEEEproof}
Apply (A1) to Lemma~\ref{lem:exact_joint_transform}: the CP-compatible process becomes a homogeneous thinning on $A\setminus A_r$, and helper locations are uniform in $A_t\setminus A_r$, yielding the kernel $\Omega_m(\cdot\,;r,t)$.
\end{IEEEproof}

For the Rayleigh case ($m=1$, $\alpha=2$) and real $s>0$, the kernels admit the closed forms
\begin{align*}
    \Psi_1(s;a,b) &= (\pi R_{\mathrm S}/R_{\mathrm E})\,s\,\ln\!\left[(b^2+s)/(a^2+s)\right], \\
    \Omega_1(s;a,b) &= 1-s\,\ln\!\left[(b^2+s)/(a^2+s)\right]/(b^2-a^2).
\end{align*}
Analogous closed forms hold for $\alpha=4$ in terms of $\arctan$.

Substituting $\widetilde{\mathcal J}^{(K)}_r$ into Theorem~\ref{thm:exact_coverage} and Corollary~\ref{cor:exact_rate} yields the tractable $\widetilde P^{(K)}_{\mathrm{cov}}(\gamma\mid r)$ and $\widetilde{\mathcal R}^{(K)}(r)$ with the same Gil-Pelaez and $\ln(1+S/Q)$ structures.
The corresponding net rate is $\widetilde R_{\mathrm{net}}^{(K)}=W(1-\beta)\widetilde{\mathcal R}^{(K)}$.

\subsection{Effective Rate Model via Order Statistics}\label{subsec:effmodel}

Since $\widetilde{\mathcal R}^{(K)}(r;\beta)$ couples to $\beta$ through both the helper count $\widetilde\mu_r=\beta M(r)$ and the order statistics of $\{T_j(r)\}_{j=1}^{K-1}$, where $M(r):=\lambda\pi(R_{\mathrm S}/R_{\mathrm E})(R_{\max}^2-r^2)$ \rev{is the mean number of visible satellites beyond the anchor}, it does not admit a $\beta$-closed form amenable to direct optimization.
\begin{revblock}
We therefore augment (A1) with two further steps: (A2) the aggregate interference $\bar I^{(K)}(r)$ and (A3) the aggregate power of the helpers are replaced by their conditional means, whereas the fading of the anchor is averaged exactly.
These approximations yield the effective-rate model
\begin{equation}
    \begin{aligned}
        \widetilde{\mathcal R}^{(K)}(r;\beta) &\approx \log_2\!\bigl(1+\rho(r;\beta)\bigr), \\
        \ln\bigl(1+\rho(r;\beta)\bigr) &:= \mathbb{E}\!\left[\ln\!\Bigl(1+\frac{a\,H_{x_0}+s}{N}\Bigr)\right] \\
        &\;= \ln\!\Bigl(1+\frac{s}{N}\Bigr)+e^{m\zeta}\sum_{k=1}^{m}E_k(m\zeta),
    \end{aligned}
    \label{eq:jensen_bound}
\end{equation}
with $N:=1+\bar G\,(b_\infty-s)$, $\zeta:=(N+s)/a$, and
\begin{equation}
    \begin{aligned}
        a(r) &:= \frac{r^{-\alpha}}{\bar\sigma^2}, \qquad s(r;\beta) := \frac{1}{\bar\sigma^2}\sum_{j=1}^{K-1}\mathbb{E}\bigl[T_j(r)^{-\alpha}\bigr], \\
        b_\infty(r) &:= \frac{2\lambda\pi R_{\mathrm S}}{R_{\mathrm E}\,\bar\sigma^2}\int_r^{R_{\max}} t^{1-\alpha}\,dt,
    \end{aligned}
    \label{eq:a_explicit}
\end{equation}
where $T_j(r)^{-\alpha}:=0$ when fewer than $j$ CP-compatible helpers are visible.
The expectation in~\eqref{eq:jensen_bound} is over the fading power $H_{x_0}$ of the anchor, and the last equality holds for integer $m$ with $E_k(x):=\int_1^\infty t^{-k}e^{-xt}\,dt$.
Here, $a(r)$ is the mean SNR of the anchor, and $\bar\sigma^2 b_\infty(r)$ is the mean aggregate power of all visible satellites beyond the anchor, so that $N-1$ is the mean interference-to-noise ratio of the non-serving satellites.
The following result characterizes $s(r;\beta)$ for any helper count.

\begin{theorem}[Helper SNR via order statistics]\label{thm:helperSNR}
Conditioned on $R_0=r$ with $M(r)>0$ and under (A1), the average helper-SNR contribution in~\eqref{eq:a_explicit} is
\begin{equation}
    s(r;\beta) = \frac{2a_\beta}{\bar\sigma^2}\int_r^{R_{\max}} t^{1-\alpha}\,q_{K-1}\bigl(a_\beta(t^2-r^2)\bigr)\,dt,
    \label{eq:s_general}
\end{equation}
where $q_k(x):=\sum_{i=0}^{k-1}e^{-x}x^i/i!$ is the probability that a Poisson random variable with mean $x$ does not exceed $k-1$.
For $\alpha=2$, it admits the closed form
\begin{equation}
    s(r;\beta) = a(r)\,\Sigma_K(\xi,\widetilde\mu_r), \qquad \xi := a_\beta r^2,
    \label{eq:s_closed}
\end{equation}
with
\begin{multline}
    \Sigma_K(\xi,\mu) = \xi e^{\xi}\sum_{n=0}^{K-2}\frac{1}{n!}\Bigl[(-\xi)^n\bigl(E_1(\xi)-E_1(\xi+\mu)\bigr) \\
    +\sum_{\ell=1}^{n}\binom{n}{\ell}(-\xi)^{n-\ell}\bigl(\Gamma(\ell,\xi)-\Gamma(\ell,\xi+\mu)\bigr)\Bigr],
    \label{eq:SigmaK_closed}
\end{multline}
where $E_1$ is as in~\eqref{eq:jensen_bound} and $\Gamma(\ell,x):=\int_x^\infty v^{\ell-1}e^{-v}\,dv$ is the upper incomplete gamma function.
\end{theorem}

\begin{IEEEproof}
See Appendix~\ref{app:proof_thm3}.
\end{IEEEproof}

The factor $q_{K-1}(\cdot)$ in~\eqref{eq:s_general} is the probability that a CP-compatible satellite at distance $t$ is among the $K-1$ nearest ones.
Theorem~\ref{thm:helperSNR} is exact under (A1) and retains the visibility boundary $R_{\max}$.
In particular, it does not require the number of CP-compatible satellites to exceed $K-1$.

\begin{lemma}[Structure of the helper SNR]\label{lem:structure}
Let $s_K(r;\beta)$ denote~\eqref{eq:s_general} for cooperation order $K$, and let $\widetilde N_r\sim\mathrm{Poisson}(\widetilde\mu_r)$ denote the number of additional CP-compatible satellites under (A1).
For any $\alpha>0$ and $K\ge 2$, the following hold.

\emph{(a)} $s_K(r;\beta)$ is strictly increasing and strictly concave in $\beta>0$, with $s_K(r;0)=0$.

\emph{(b)} Its slope satisfies
\begin{equation}
    \beta\,\frac{\partial s_K(r;\beta)}{\partial\beta} = K\,s_K(r;\beta)-(K-1)\,s_{K+1}(r;\beta).
    \label{eq:slope}
\end{equation}

\emph{(c)} With $(x)^+:=\max(x,0)$,
\begin{equation}
    0 \le b_\infty(r)\,\beta-s_K(r;\beta) \le a(r)\,\mathbb{E}\bigl[(\widetilde N_r-K+1)^+\bigr].
    \label{eq:hl_bound}
\end{equation}
\end{lemma}

\begin{IEEEproof}
See Appendix~\ref{app:proof_lem3}.
\end{IEEEproof}

The difference $s_{K+1}-s_K$ is the average SNR contribution of the $K$th CP-compatible satellite, so that Lemma~\ref{lem:structure}(b) gives the slope of the helper SNR in closed form.
By Lemma~\ref{lem:structure}(c), when the CP-compatible satellites are fewer than the target, i.e., $\widetilde\mu_r\ll K-1$, all of them cooperate and the helper SNR is linear in $\beta$ with slope $b_\infty(r)$.
When they are abundant, i.e., $\widetilde\mu_r\gg K-1$, the helper SNR saturates below $(K-1)a(r)$ as $\beta$ grows.
\end{revblock}

\subsection{Closed-Form CP Design Rule}\label{subsec:cp_rule}

\begin{revblock}
Substituting Theorem~\ref{thm:helperSNR} into~\eqref{eq:jensen_bound}, the conditional net rate admits the effective-rate model
\begin{equation}
    \widetilde R^{(K)}_{\mathrm{net}}(r;\beta) \;\approx\; W(1-\beta)\log_2\!\bigl(1+\rho(r;\beta)\bigr).
    \label{eq:effSNR_saturated}
\end{equation}
Enlarging $\beta$ increases the helper SNR and removes the helpers from the interference, while the prefactor $1-\beta$ accounts for the CP overhead.
To obtain a closed-form maximizer, we linearize $\rho(r;\beta)$ around a reference CP ratio $\beta_0\in(0,1)$ as $\rho(r;\beta)\approx a_{\mathrm{eff}}+b_{\mathrm{eff}}\,\beta$, with the tangent coefficients
\begin{align}
    b_{\mathrm{eff}} &:= \frac{\partial\rho}{\partial\beta}\bigg|_{\beta_0} = (1+\rho)\Bigl[\frac{\bar G}{N}+\frac{(1-\bar G)\,m}{a}\,e^{m\zeta}E_m(m\zeta)\Bigr]s_K', \notag\\
    a_{\mathrm{eff}} &:= \rho(r;\beta_0)-\beta_0\,b_{\mathrm{eff}},
    \label{eq:b_eff}
\end{align}
where $a\equiv a(r)$, the quantities $\rho$, $N$, and $\zeta$ of~\eqref{eq:jensen_bound} are evaluated at $\beta_0$, and $s_K':=[K s_K-(K-1)s_{K+1}]/\beta_0$ is the slope of the helper SNR $s_K\equiv s_K(r;\beta_0)$ by Lemma~\ref{lem:structure}(b).
By Lemma~\ref{lem:structure}, $b_{\mathrm{eff}}>0$.
The effective-rate model then becomes
\begin{equation}
    \widetilde R^{(K)}_{\mathrm{net}}(r;\beta) \;\approx\; W(1-\beta)\log_2\!\bigl(1+a_{\mathrm{eff}}+b_{\mathrm{eff}}\,\beta\bigr).
    \label{eq:linear_model}
\end{equation}
\par
\end{revblock}

\paragraph*{Closed-form maximizer}
The \rev{maximizer of the linearized model~\eqref{eq:linear_model}} admits a closed-form expression via the principal branch of the Lambert $W$ function~\cite{corless1996lambert}.

\begin{proposition}[Closed-form CP design rule]\label{prop:lambertW}
\rev{Consider the model~\eqref{eq:linear_model} with the coefficients~\eqref{eq:b_eff} and $a_{\mathrm{eff}}>-1$}, conditioned on $R_0=r$ with $M(r)>0$, \rev{and} suppose the interior-optimum condition
\begin{equation}
    b_{\mathrm{eff}} \;>\; \bigl(1+a_{\mathrm{eff}}\bigr)\ln\!\bigl(1+a_{\mathrm{eff}}\bigr)
    \label{eq:interior_cond}
\end{equation}
holds; otherwise \rev{the maximizer of~\eqref{eq:linear_model}} is at the boundary $\beta=0$ (anchor-only).
Then the unique \rev{maximizer $\beta^{\diamond}(r;\beta_0)$ of the right-hand side of~\eqref{eq:linear_model} over $\beta\in[0,1]$} admits the closed-form expression
\begin{equation}
    \beta^{\diamond}(r;\beta_0) \;=\; \frac{z^{\star} - 1 - a_{\mathrm{eff}}}{b_{\mathrm{eff}}},
    \label{eq:beta_diamond}
\end{equation}
where $z^{\star}$ is the unique \rev{positive} solution of
\begin{equation}
    z\,\ln(e\,z) \;=\; \mathcal{B}, \qquad \mathcal{B} \;:=\; b_{\mathrm{eff}} + 1 + a_{\mathrm{eff}},
    \label{eq:Aeq}
\end{equation}
given explicitly via the principal branch $W_0$ of the Lambert $W$ function as
\begin{equation}
    z^{\star} \;=\; e^{\,W_0(\mathcal{B}\,e)\,-\,1}.
    \label{eq:zstar}
\end{equation}
\end{proposition}

\begin{IEEEproof}
With \rev{the local} shorthand $a\equiv \rev{a_{\mathrm{eff}}>-1}$ and $b\equiv \rev{b_{\mathrm{eff}}}>0$, \rev{where $a+b>0$ since $a+b\beta_0=\rho(r;\beta_0)>0$,} direct differentiation of~\rev{\eqref{eq:linear_model}} gives
\begin{equation*}
    \frac{\partial^{2} \widetilde R^{(K)}_{\mathrm{net}}}{\partial\beta^{2}}
    = -\frac{W}{\ln 2}\!\left[\frac{2b}{1+a+b\beta} + \frac{(1-\beta)\,b^{2}}{(1+a+b\beta)^{2}}\right] < 0
\end{equation*}
on $\beta\in[0,1]$, so \rev{the right-hand side of~\eqref{eq:linear_model}} is strictly concave on $[0,1]$.
\rev{Its derivative at $\beta=1$ is negative, and its} derivative at $\beta=0$ is positive iff~\eqref{eq:interior_cond} holds, in which case a unique interior maximizer exists.
Setting the derivative to zero gives
\begin{equation}
    \frac{(1-\beta)\,b}{(1+a+b\beta)\ln 2} \;=\; \log_2\!\bigl(1+a+b\beta\bigr).
    \label{eq:stationarity}
\end{equation}
Introducing $z:=1+a+\rev{b\beta}$, so that $\beta=(z-1-a)/\rev{b}$ and $1-\beta=(\mathcal{B}-z)/\rev{b}$ with $\mathcal{B}$ as in~\eqref{eq:Aeq}, \eqref{eq:stationarity} simplifies to $(\mathcal{B}-z)/z=\ln z$, i.e.\rev{,} $z(\ln z+1)=\mathcal{B}$. Setting $w:=\ln(ez)=\ln z+1$ yields $z=e^{w-1}$ and $we^{w-1}=\mathcal{B}$, hence $we^{w}=\mathcal{B}e$ and $w=W_0(\mathcal{B}e)$.
\end{IEEEproof}

\begin{revblock}
Proposition~\ref{prop:lambertW} does not fix the reference $\beta_0$.
With the tangent coefficients~\eqref{eq:b_eff}, the right-hand sides of~\eqref{eq:effSNR_saturated} and~\eqref{eq:linear_model} have the same value and the same derivative at $\beta=\beta_0$.
The following result shows that choosing the reference self-consistently yields the maximizer of~\eqref{eq:effSNR_saturated} itself.

\begin{proposition}[Self-consistent coefficients]\label{prop:selfcons}
Under the effective-rate model~\eqref{eq:effSNR_saturated}, conditioned on $R_0=r$ with $M(r)>0$, the following hold for any $\alpha>0$, $K\ge 2$, and $\bar G\in[0,1]$.

\emph{(a)} The right-hand side of~\eqref{eq:effSNR_saturated} is strictly concave in $\beta\in[0,1]$.

\emph{(b)} Suppose that~\eqref{eq:interior_cond} holds as $\beta_0\to 0$; otherwise, the maximizer of~\eqref{eq:effSNR_saturated} is at the boundary $\beta=0$.
Then the maximizer $\beta^{\diamond}(r)$ of the right-hand side of~\eqref{eq:effSNR_saturated} over $\beta\in[0,1]$ is the unique solution in $(0,1)$ of
\begin{equation}
    \beta^{\diamond}(r) = \beta^{\diamond}\bigl(r;\beta^{\diamond}(r)\bigr),
    \label{eq:selfcons}
\end{equation}
where $\beta^{\diamond}(r;\beta_0)$ denotes the right-hand side of~\eqref{eq:beta_diamond}, which is well defined for every $\beta_0\in(0,1)$ since $\mathcal{B}>1$.

\emph{(c)} For $\beta_0\in(0,1)$, $\beta^{\diamond}(r;\beta_0)$ is larger than $\beta_0$ if $\beta_0<\beta^{\diamond}(r)$ and smaller than $\beta_0$ if $\beta_0>\beta^{\diamond}(r)$.
\end{proposition}

\begin{IEEEproof}
See Appendix~\ref{app:proof_prop2}.
\end{IEEEproof}

By Proposition~\ref{prop:selfcons}(b), the rule~\eqref{eq:beta_diamond} with the coefficients at its own output maximizes the model~\eqref{eq:effSNR_saturated}.
By Proposition~\ref{prop:selfcons}(c), a bisection on $[0,1]$ converges to $\beta^{\diamond}(r)$ without an initial guess: the midpoint $\beta_0$ replaces the lower end if the right-hand side of~\eqref{eq:beta_diamond} exceeds $\beta_0$, and the upper end otherwise.
The interval always contains $\beta^{\diamond}(r)$, so the procedure cannot diverge, and an accuracy of $10^{-9}$ takes $30$ steps.
The condition in (b) does not depend on $K$ and, for Rayleigh fading with $\bar G=0$, reads $b_\infty(r)>a(r)$.
\end{revblock}%
The maximizer \rev{$\beta^{\diamond}(r)$ should be} interpreted as the optimizer of the effective-rate surrogate~\eqref{eq:effSNR_saturated}, not as the exact optimizer of the original stochastic-geometry net rate\rev{; Section~\ref{sec:numerical} quantifies the resulting net-rate loss}.
For practical deployment, $\beta^{\diamond}(r)$ may be clipped to any implementable range $[\beta_{\min},\beta_{\max}]\subset[0,1]$.

\begin{revblock}
When all CP-compatible satellites cooperate in a dense constellation, the rule follows a scaling law.

\begin{corollary}[Helper-limited regime]\label{cor:Ksat}
Let $\bar G=0$ and $K\to\infty$, i.e., consider the noise-limited regime in which all CP-compatible satellites cooperate.
Then, as $\mathcal{B}_\infty:=b_\infty(r)+1+a(r)\to\infty$ for a fixed $a(r)$,
\begin{equation}
    \beta^{\diamond}(r) \;=\; \frac{1}{\ln \mathcal{B}_\infty} + O\!\!\left(\frac{\ln\ln \mathcal{B}_\infty}{(\ln \mathcal{B}_\infty)^{2}}\right).
    \label{eq:scaling}
\end{equation}
\end{corollary}
\end{revblock}

\begin{IEEEproof}
\rev{By Lemma~\ref{lem:structure}(c), $s(r;\beta)=b_\infty(r)\,\beta$ as $K\to\infty$, so that $N=1$ and $\zeta=(1+b_\infty\beta)/a$.
Since $e^{m\zeta}\sum_{k=1}^{m}E_k(m\zeta)=1/\zeta+O(\zeta^{-2})$, \eqref{eq:jensen_bound} gives $\ln(1+\rho)=\ln(1+a+b_\infty\beta)+O((b_\infty\beta)^{-2})$.
Hence, as $b_\infty\beta$ grows, \eqref{eq:effSNR_saturated} approaches~\eqref{eq:linear_model} with $a_{\mathrm{eff}}=a(r)$ and $b_{\mathrm{eff}}=b_\infty(r)$, and $\beta^{\diamond}(r)$ differs from~\eqref{eq:beta_diamond} with $\mathcal{B}=\mathcal{B}_\infty$ by $O(\ln\mathcal{B}_\infty/b_\infty^{2})$.}
For large \rev{$\mathcal{B}_\infty$}, the expansion $W_0(\mathcal{B}e)=\ln(\mathcal{B}e)-\ln\ln(\mathcal{B}e)+o(1)$ gives $z^{\star}=e^{W_0(\mathcal{B}e)-1}\approx \mathcal{B}e/[\ln(\mathcal{B}e)\,e]=\mathcal{B}/(\ln \mathcal{B}+1)$.
Substituting into~\eqref{eq:beta_diamond} and using \rev{$\mathcal{B}_\infty-1-a(r)=b_\infty(r)$ yields $\beta^{\diamond}(r)\ln\mathcal{B}_\infty\to 1$ as $\mathcal{B}_\infty\to\infty$}. The error term follows from the next-order Lambert $W$ expansion, whose correction contains the factor $\ln\ln \mathcal{B}$.
\end{IEEEproof}

\begin{revblock}
Since $\rho(r;\beta)$ depends on $K$ only through the helper SNR, Lemma~\ref{lem:structure}(c) implies that $\beta^{\diamond}(r)$ becomes independent of $K$ when $\widetilde\mu_r\ll K-1$, for any $\bar G$.
For a fixed $r$, $b_\infty(r)$ is proportional to $\lambda$, and the satellite density enters~\eqref{eq:scaling} only through $\ln\mathcal{B}_\infty$, yielding a weak (logarithmic) density sensitivity in dense constellations.

Propositions~\ref{prop:lambertW} and~\ref{prop:selfcons} are conditional on $R_0=r$.
For deployment, we evaluate the rule at the median anchor distance
\begin{equation}
    r_{\mathrm{med}} := \sqrt{R_{\min}^2+\frac{\ln 2}{\lambda\pi R_{\mathrm S}/R_{\mathrm E}}},
    \label{eq:rmed}
\end{equation}
which tends to $R_{\min}$ as the density grows.
\end{revblock}

\section{Numerical Results}
\label{sec:numerical}

In this section, we \rev{verify the analysis, validate the signal model at the OFDM level, compare the proposed scheme with reference schemes, and validate the CP design rule against the exact model}.
Simulation parameters are listed in Table~\ref{tab:sim_params} unless otherwise stated.
\rev{In Table~\ref{tab:sim_params}, the EIRP density gives $P G_s=48.8$~dBW over the bandwidth $W$ in~\eqref{eq:sigmabar_explicit}.}
The separate entries $G_s$ and $G_i$ are reported only to specify the normalized interference-gain ratio $\bar G=G_i/G_s$, and should not be multiplied by the EIRP a second time.
The Monte Carlo curves evaluate the original $K$-nearest cooperative scheme, while the ``Exact'' and ``Tractable'' curves come from Sections~\ref{sec:exact_char} and~\ref{sec:tractable_char}, respectively.
In the CP-ratio sweep, the total OFDM symbol duration is held fixed at $T_{\mathrm{sym}}^{\mathrm{ref}}=71.4\,\mu$s with $T_{\mathrm{CP}}=\beta T_{\mathrm{sym}}^{\mathrm{ref}}$ and $T_u=(1-\beta)T_{\mathrm{sym}}^{\mathrm{ref}}$, which sweeps a custom NTN waveform around the 15-kHz NR reference symbol duration.
\rev{The value $\beta=0.07$ approximates the normal CP of NR ($\beta=0.066$), and $\beta=0.20$ is the CP ratio of the extended CP.}

\subsection{Validation of the Analytical Framework}

\begin{figure}[!t]
\centering
\includegraphics[width=0.85\columnwidth]{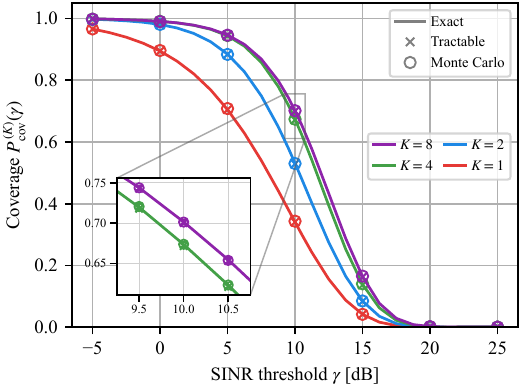}
\caption{Coverage probability \rev{versus} SINR threshold $\gamma$ ($\lambda|A|=30$, $\beta=0.1$) for $K\in\{1,2,4,8\}$. \rev{Lines: exact (Section~\ref{sec:exact_char}); crosses: tractable (Section~\ref{sec:tractable_char}); circles: Monte Carlo with $10^5$ realizations. The inset enlarges the curves for $K=4$ and $K=8$ around $10$~dB.}}
\label{fig:validation}
\end{figure}

Fig.~\ref{fig:validation} compares the Monte Carlo simulation of the original cooperative scheme with the exact and tractable characterizations of Sections~\ref{sec:exact_char} and~\ref{sec:tractable_char}, for several cooperation orders $K$.
The exact characterization closely matches the Monte Carlo simulation over the entire SINR range, validating the order-statistic treatment of the proposed cooperative scheme.
The tractable characterization \rev{deviates from the exact result by less than $0.004$}, confirming that the duty-cycle approximation captures the CP-compatibility structure across the operating range.
The figure also confirms the cooperative gain: as $K$ increases from $1$, more timing-compatible satellites contribute to the desired signal while being removed from the near-interference field.
The marginal returns diminish once helper availability saturates.

\begin{table}[!t]
\caption{Simulation parameters. Monte Carlo uses $10^5$ realizations per operating point \rev{unless otherwise stated}.}
\label{tab:sim_params}
\centering
\begin{tabular}{lc}
\hline
Parameter & Value \\
\hline
Earth radius, $R_{\mathrm E}$ & 6371 km \\
Satellite altitude, $h=R_{\mathrm S}-R_{\mathrm E}$ & 600 km \\
Minimum elevation angle, $\epsilon_{\min}$ & $10^\circ$ \\
Carrier frequency, $f_c$ & 2 GHz \\
System bandwidth, $W$ & 30 MHz \\
Path-loss exponent, $\alpha$ & 2 \\
Nakagami parameter, $m$ & 1 \\
Mean number of visible satellites, $\lambda |A|$ & \rev{$\{10, 20, 30, 60, 100\}$} \\
Cooperation order, $K$ & $\{1,2,3,4,6,8,12\}$ \\
CP ratio, $\beta=C/D$ & swept \\
\rev{Satellite EIRP density, $P G_s/W$} & \rev{34 dBW/MHz} \\
Serving-link antenna gain, $G_s$ & 30 dBi \\
Interfering-link antenna gain, $G_i$ & 10 dBi \\
UT antenna gain, $G_{\mathrm{UT}}$ & 0 dBi \\
Receiver noise figure, $F$ & 7 dB \\
Thermal noise PSD, $N_0$ & $-174$ dBm/Hz \\
Reference OFDM symbol duration, $T_{\mathrm{sym}}^{\mathrm{ref}}$ & 71.4 $\mu$s \\
Normalized interference-gain ratio, $\bar G$ & $-20$ dB \\
\hline
\end{tabular}
\end{table}

\subsection{\rev{Validation of the Signal Model}}
\label{subsec:signal_validation}

\begin{figure}[!t]
\centering
\includegraphics[width=0.85\columnwidth]{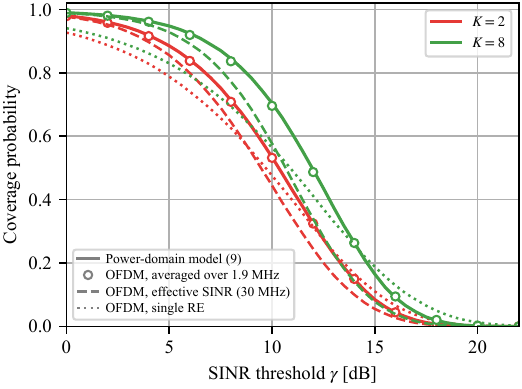}
\caption{\rev{OFDM-level validation of the power-domain model ($\lambda|A|=30$, $\beta=0.1$): coverage probability of the SINR in~\eqref{eq:SINR_def} and of the SINR measured after the FFT of the superposed CP-OFDM waveforms.}}
\label{fig:ofdm_validation}
\end{figure}

\begin{revblock}
We validate the power-domain model at the OFDM level with $4\times 10^4$ realizations.
For each realization, the serving satellites transmit the same CP-OFDM symbol with independent carrier phases, and the received waveform is their time-domain superposition with the residual delays.
The UT applies a single FFT window aligned to the anchor and estimates the composite channel on each subcarrier.
Fig.~\ref{fig:ofdm_validation} shows that the SINR averaged over as little as $1.9$~MHz follows~\eqref{eq:SINR_def}, with a coverage difference of at most $0.010$.
The effective SINR over the $30$-MHz allocation, i.e., the SINR of a frequency-flat channel with the same achievable rate, is lower than~\eqref{eq:SINR_def} by $0.7$ to $1.3$~dB in the median.
The SINR on a single resource element has a different distribution, which confirms that~\eqref{eq:SINR_def} is an averaged quantity.
The rate evaluated at~\eqref{eq:SINR_def} therefore upper-bounds the achievable rate, as noted in Section~\ref{sec:exact_char}, and exceeds it by about $7$ to $10\%$ in this setting.
\end{revblock}

\subsection{\rev{Gain of CP-Compatible Cooperation}}

\begin{figure}[!t]
\centering
\includegraphics[width=0.85\columnwidth]{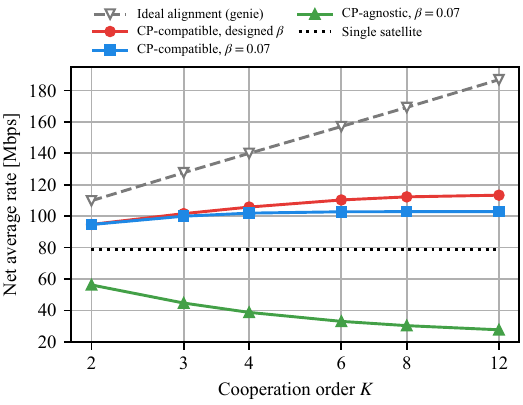}
\caption{\rev{Net average rate versus cooperation order $K$ ($\lambda|A|=30$): single satellite, CP-agnostic cooperation, CP-compatible cooperation with the normal and the designed CP ratio, and ideal alignment.}}
\label{fig:scheme_comparison}
\end{figure}

\begin{revblock}
Fig.~\ref{fig:scheme_comparison} compares the proposed scheme with three references under the normal CP for $\lambda|A|=30$, using $3\times 10^5$ realizations.
In the CP-agnostic scheme, all $K$ nearest satellites cooperate under the same dispatch.
A signal arriving outside the CP by a fraction $\delta$ of the useful symbol contributes the useful power $(1-\delta)^2$ and the self-interference $1-(1-\delta)^2$ of its link power~\cite{speth1999optimum}.
This scheme yields a rate $29$ to $65\%$ below that of single-satellite transmission, due to this self-interference.
CP-compatible cooperation yields a gain of $20$ to $31\%$ with the normal CP.
This gain saturates beyond $K=4$, since only about two CP-compatible satellites are available on average.
With the CP ratio designed below, the gain grows to $34\%$ for $K=4$ and $43\%$ for $K=12$.
The gap to ideal alignment results from the common symbol timing, since ideal alignment would require a separate OFDM modulation for each UT at every satellite.
\end{revblock}

\subsection{Net Rate and Optimal CP Design}

\begin{figure}[!t]
\centering
\includegraphics[width=0.85\columnwidth]{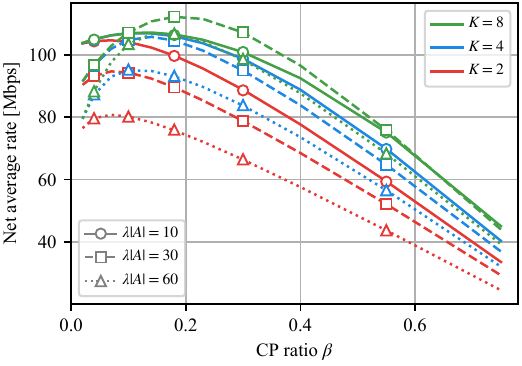}
\caption{Net average rate versus CP ratio $\beta$, for $K\in\{2,4,8\}$ and $\lambda|A|\in\{10,30,60\}$. Solid/dashed/dotted lines: tractable analysis; markers: Monte Carlo \rev{with $10^5$ realizations}.}
\label{fig:netrate_beta}
\end{figure}

Increasing the CP ratio admits more timing-compatible helpers into the cooperative set and therefore improves coverage, but it also reduces the useful symbol fraction.
This trade-off is illustrated in Fig.~\ref{fig:netrate_beta}, which shows the net average rate versus the CP ratio for representative cooperation orders $K\in\{2,4,8\}$ and satellite densities $\lambda|A|\in\{10,30,60\}$.

The curves are unimodal.
For small $\beta$, the system is helper-limited and admitting more timing-compatible helpers improves spectral efficiency.
Once the target cooperation order is supported, however, the cooperative gain saturates while the \rev{useful symbol fraction} $1-\beta$ continues to \rev{decrease} linearly.
The net rate is therefore maximized at an intermediate CP ratio, justifying the net-rate metric over coverage-only optimization.

In what follows, the benchmark $\beta^{\star}$ is \rev{the maximizer of the net rate of the original cooperative scheme, which retains the periodic CP-compatibility structure.
It is obtained by Monte Carlo simulation with $4\times 10^5$ realizations over a CP-ratio grid with a step of $0.01$, where the same satellite and fading realizations are used for all CP ratios.}
This benchmark is used only as an offline reference.

\begin{figure}[!t]
\centering
\includegraphics[width=0.85\columnwidth]{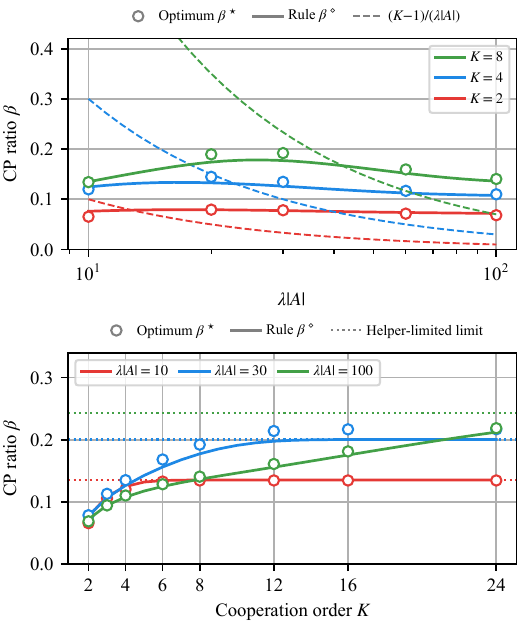}
\caption{\rev{Rate-optimal CP ratio versus $\lambda|A|$ (top) and versus $K$ (bottom, \mbox{$K\le 24$}). Markers: benchmark $\beta^{\star}$; solid lines: design rule $\beta^{\diamond}$ of Proposition~\ref{prop:selfcons}; dashed lines: inverse-density heuristic; dotted lines: helper-limited limit of the rule ($K\to\infty$).}}
\label{fig:fig4_lambertW}
\end{figure}

\begin{revblock}
Fig.~\ref{fig:fig4_lambertW} illustrates $\beta^{\star}$ as a function of $\lambda|A|$ and of $K$, together with the design rule $\beta^{\diamond}$ of Proposition~\ref{prop:selfcons} evaluated at $r_{\mathrm{med}}$.
As observed in the figure, $\beta^{\star}$ varies only weakly with the satellite density, whereas the inverse-density heuristic $(K-1)/(\lambda|A|)$ decays rapidly.
In contrast, the cooperation order has a pronounced effect.
Specifically, $\beta^{\star}$ increases with $K$ and saturates once $K-1$ is well above the mean number of CP-compatible satellites, where the rule converges to its helper-limited limit.
The rule follows $\beta^{\star}$ within $0.02$ over the whole range.
\end{revblock}

\begin{table}[!t]
\caption{Design guidelines for the baseline link budget: CP ratio $\beta^{\diamond}$ from the design rule, and net-rate loss with respect to the optimum of the exact model (maximum over $\lambda|A|\in\{10,20,30,60,100\}$) when $\beta^{\diamond}$, the normal CP ($\beta=0.066$), or the extended-CP ratio ($\beta=0.20$) is used.}
\label{tab:design_guidelines}
\centering
\footnotesize
\setlength{\tabcolsep}{4pt}
\begin{tabular}{@{}c ccc ccc cc@{}}
\toprule
 & \multicolumn{3}{c}{$\beta^{\diamond}$ at $\lambda|A|$} & \multicolumn{3}{c}{Loss [\%] with} & \multicolumn{2}{c}{Gain$^{\dagger}$ [\%]} \\
\cmidrule(lr){2-4}\cmidrule(lr){5-7}\cmidrule(l){8-9}
$K$ & 10 & 30 & 100 & $\beta^{\diamond}$ & normal CP & ext.\ CP & \eqref{eq:SINR_def} & achievable \\
\midrule
2 & 0.08 & 0.08 & 0.07 & 0.05 & 0.1 & 8.3 & 20 & 12 \\
3 & 0.11 & 0.11 & 0.09 & 0.03 & 2.0 & 5.4 & 28 & 18 \\
4 & 0.12 & 0.13 & 0.11 & 0.06 & 4.3 & 3.9 & 34 & 21 \\
6 & 0.13 & 0.16 & 0.12 & 0.10 & 7.5 & 2.5 & 39 & 25 \\
8 & 0.13 & 0.18 & 0.14 & 0.11 & 9.7 & 1.8 & 42 & 27 \\
12 & 0.13 & 0.20 & 0.16 & 0.11 & 13.5 & 1.1 & 43 & 27 \\
\bottomrule
\end{tabular}
\\[2pt] {\footnotesize $^{\dagger}$Net-rate gain over single-satellite transmission with the normal CP at $\lambda|A|=30$, using $\beta^{\diamond}$, for the rate at~\eqref{eq:SINR_def} and for the achievable rate.}
\end{table}

\paragraph*{Comparison of \rev{CP design rules}}
\begin{revblock}
Table~\ref{tab:design_guidelines} lists the net-rate loss with respect to the benchmark $\beta^{\star}$.
The proposed rule loses less than $0.2\%$ over all cooperation orders and satellite densities and is evaluated in a few milliseconds.
For the achievable rate, obtained by the waveform-level simulation of Section~\ref{subsec:signal_validation} with $10^5$ realizations, it loses less than $0.5\%$ for twenty or more visible satellites.

Table~\ref{tab:robustness} lists the worst-case loss when the link budget departs from the baseline, where the benchmark $\beta^{\star}$ is recomputed for each setting.
The loss of the proposed rule stays below $1\%$ for $\bar G$ from $-30$ to $0$~dB, for SNR offsets from $-15$ to $+6$~dB, and for the path-loss exponents and Nakagami parameters given below the table.
In contrast, when the interference term in $\rho(r;\beta)$ is neglected, the loss grows with $\bar G$ and reaches $42\%$ at $\bar G=0$~dB.
\end{revblock}

\begin{table}[!t]
\caption{Worst-case net-rate loss [\%] with respect to $\beta^{\star}$ over $K\in\{2,3,4,6,8,12\}$ and $\lambda|A|\in\{10,20,30,60,100\}$.}
\label{tab:robustness}
\centering
\footnotesize
\setlength{\tabcolsep}{3.5pt}
\begin{tabular}{@{}lcccccc@{}}
\toprule
$\bar G$ [dB] & $-30$ & $-20$ & $-15$ & $-10$ & $-5$ & $0$ \\
\midrule
Proposed rule & 0.16 & 0.11 & 0.10 & 0.08 & 0.05 & 0.42 \\
No interference term & 0.49 & 3.60 & 8.83 & 17.79 & 29.26 & 42.19 \\
\midrule
SNR offset [dB] & $-15$ & $-6$ & $-3$ & $0$ & $+3$ & $+6$ \\
\midrule
Proposed rule & 0.06 & 0.11 & 0.11 & 0.11 & 0.11 & 0.12 \\
\bottomrule
\end{tabular}
\\[2pt] {\footnotesize For $(\alpha,m)=(3,1)$, $(4,1)$, and $(2,4)$, the loss of the proposed rule is $0.31$, $0.87$, and $0.14\%$.}
\end{table}

\subsection{\rev{Design Guidelines}}

\begin{revblock}
Table~\ref{tab:design_guidelines} also summarizes the design guidelines that follow from the analysis.
The CP ratio is determined mainly by the cooperation order and, for $\lambda|A|\ge 20$, depends only weakly on the satellite density.
For $K=2$, the normal CP is sufficient.
For $K\ge 6$, the CP ratio of the extended CP loses less than $3\%$, whereas the normal CP loses up to $13.5\%$.
For $\lambda|A|=30$, the gain over single-satellite transmission grows from $20\%$ for $K=2$ to $42\%$ for $K=8$ and only slowly beyond.
For the achievable rate, the gains of Table~\ref{tab:design_guidelines} are $12$ to $27\%$.
\end{revblock}
\section{Conclusion}
\label{sec:conclusion}
Multi-LEO cooperative downlink transmission cannot inherit the timing-alignment assumptions of terrestrial cooperative analyses\rev{, since} large inter-satellite propagation delays push cooperative signals outside the OFDM CP.
This paper formalized that view through the first stochastic-geometry framework to embed the OFDM CP constraint into multi-LEO cooperative downlink transmission.
\rev{The framework yields} exact and tractable characterizations of the SINR coverage and ergodic rate \rev{and} a closed-form CP design rule through the Lambert $W$ function.
\rev{The rule stays within $1\%$ of the net-rate optimum of the exact model for all considered link budgets, without calibration.}
\rev{For the baseline link budget, the results have three design implications.}
\rev{First, without the restriction to the satellites whose residual delays fit within the CP, cooperation yields a lower rate than single-satellite transmission.}
\rev{Second, the CP should be chosen together with the number of cooperating satellites: the normal CP suffices for two, whereas six or more favor the CP ratio of the extended CP.}
\rev{Third, for twenty or more visible satellites, this choice depends only weakly on the satellite density.}

\rev{The analysis targets CP-OFDM, the waveform of NR NTN, in which the CP limits the set of satellites that can cooperate.}
Several extensions remain open, including \rev{delay--Doppler waveforms such as orthogonal time frequency space (OTFS) modulation~\cite{hadani2017otfs},} anchor selection that jointly trades anchor-link budget for CP-compatible helper count, non-homogeneous and orbit-aware constellations with shadowed-Rician fading, and coherent joint transmission with inter-satellite phase pre-alignment.

\appendices

\section{Proof of Lemma~\ref{lem:exact_joint_transform}}\label{app:proof_lem_exact_joint_transform}

Fix $r$.
The anchor contributes $\mathbb{E}[e^{-u H_{x_0}r^{-\alpha}}]=Q_m(u,r)$ in both cases.

\emph{Case (i): $K=1$.}
The serving set is $\Phi_s^{\mathrm{exact}}(r)=\{x_0\}$, so all visible satellites in $\Phi\cap(A\setminus A_r)$ act as interferers.
Since $\Phi$ is a homogeneous SPPP of density $\lambda$, the PGFL on $A\setminus A_r$ yields the exponential factor in~\eqref{eq:joint_K1} with the radial intensity $2\pi\lambda(R_{\mathrm S}/R_{\mathrm E})t$ for $t\in[r,R_{\max}]$.

\emph{Case (ii): $K\ge 2$.}
Conditioned on $R_0=r$, the restrictions of $\Phi$ to the disjoint regions $A_{\mathrm{CP}}^{+}(r)$ and $A_{\mathrm{CP}}^{c}(r)$ are independent PPPs by the restriction theorem for Poisson processes.
The CP-incompatible process contributes only to the interference, yielding the SPPP PGFL factor $\mathcal{L}_{\mathrm{cp}^{c}\mid r}(v)$.
The CP-compatible contribution splits by $N_e(r)$.
For $N_e(r)=n<K-1$, all helpers are selected and i.i.d.\ on $[r,R_{\max}]$ with density $\propto d\Lambda_r$, giving $\Xi_r(u)^n$ weighted by the Poisson mass $e^{-\mu_r}\mu_r^n/n!$ and summed over $n=0,\dots,K-2$ (first term in the bracket).
For $N_e(r)\ge K-1$, we condition on $T_{K-1}(r)=t$ and apply the order-statistic property of a non-homogeneous PPP.
The $(K-1)$th helper then contributes $Q_m(u,t)$, the remaining $K-2$ helpers are i.i.d.\ on $[r,t]$ with density $\propto d\Lambda_r$ giving $\Xi_r(u;t)^{K-2}$, and the residual CP-compatible interference on $(t,R_{\max}]$ contributes $\exp(-\int_t^{R_{\max}}g_m(v,s)\,d\Lambda_r(s))$.
Averaging against $f_{T_{K-1}\mid r}(t)$ yields the second term.
\noindent\hfill\IEEEQED

\section{\rev{Proofs of Theorem~\ref{thm:helperSNR}, Lemma~\ref{lem:structure}, and Proposition~\ref{prop:selfcons}}}\label{app:proofs_VE}

\begin{revblock}
Throughout this appendix, $k:=K-1$, $a_1:=\lambda\pi R_{\mathrm S}/R_{\mathrm E}$ so that $a_\beta=\beta a_1$, and $V:=R_{\max}^2-r^2$.

\subsection{Proof of Theorem~\ref{thm:helperSNR}}\label{app:proof_thm3}

Under (A1), conditioned on $R_0=r$, the additional CP-compatible satellites form a Poisson process on $[r,R_{\max}]$ with intensity $\widetilde\ell_r(t)=2a_\beta t$ and cumulative measure $\widetilde\Lambda_r(t)=a_\beta(t^2-r^2)$.
The $j$th nearest helper distance $T_j(r)$ has density $e^{-\widetilde\Lambda_r(t)}\widetilde\Lambda_r(t)^{j-1}\widetilde\ell_r(t)/(j-1)!$ on $[r,R_{\max}]$ and a point mass at $\infty$, where its contribution is zero.
Summing $\mathbb{E}[T_j(r)^{-\alpha}]$ over $j=1,\dots,k$ gives~\eqref{eq:s_general}.
For $\alpha=2$, the substitution $v=a_\beta(t^2-r^2)$ gives $s(r;\beta)=a(r)\,\xi\int_0^{\widetilde\mu_r}q_k(v)/(\xi+v)\,dv$.
Expanding $v^n=\sum_{\ell=0}^{n}\binom{n}{\ell}(\xi+v)^{\ell}(-\xi)^{n-\ell}$ in $q_k(v)$ reduces each term to $\int_0^{\mu}(\xi+v)^{\ell-1}e^{-v}\,dv$, which equals $e^{\xi}[E_1(\xi)-E_1(\xi+\mu)]$ for $\ell=0$ and $e^{\xi}[\Gamma(\ell,\xi)-\Gamma(\ell,\xi+\mu)]$ for $\ell\ge 1$.
This yields~\eqref{eq:SigmaK_closed}.
\noindent\hfill\IEEEQED

\subsection{Proof of Lemma~\ref{lem:structure}}\label{app:proof_lem3}

With $u=t^2-r^2$, $\kappa(u):=(r^2+u)^{-\alpha/2}$, and $\vartheta_k(x):=x\,q_k(x)$, \eqref{eq:s_general} reads
\begin{equation}
    \bar\sigma^2 s_K(r;\beta)=\int_0^{V}\frac{\kappa(u)}{u}\,\vartheta_k(\beta a_1 u)\,du.
    \label{eq:app_h}
\end{equation}
Since $x\,q_k'(x)=-k\,[q_{k+1}(x)-q_k(x)]$, we have $\vartheta_k'(x)=(k+1)\,q_k(x)-k\,q_{k+1}(x)$, and differentiating~\eqref{eq:app_h} under the integral sign gives~\eqref{eq:slope}.
For (a), let $\bar\kappa(x):=\kappa(x/a_\beta)$, which is positive and strictly decreasing.
The substitution $x=a_\beta u$ and an integration by parts give $\bar\sigma^2\beta\,\partial s_K/\partial\beta=\int_0^{\widetilde\mu_r}\bar\kappa\,\vartheta_k'\,dx=\bar\kappa(\widetilde\mu_r)\,\vartheta_k(\widetilde\mu_r)-\int_0^{\widetilde\mu_r}\vartheta_k\,d\bar\kappa>0$.
Similarly, $x\,\vartheta_k''(x)=-\frac{d}{dx}[x^{k+1}e^{-x}]/(k-1)!$, so that $\bar\sigma^2\beta^2\,\partial^2 s_K/\partial\beta^2=\int_0^{\widetilde\mu_r}x\,\bar\kappa\,\vartheta_k''\,dx=-[\bar\kappa(\widetilde\mu_r)\,\widetilde\mu_r^{\,k+1}e^{-\widetilde\mu_r}-\int_0^{\widetilde\mu_r}x^{k+1}e^{-x}\,d\bar\kappa]/(k-1)!<0$.
For (c), \eqref{eq:app_h} and~\eqref{eq:a_explicit} give $\bar\sigma^2[b_\infty(r)\beta-s_K(r;\beta)]=\int_0^{V}\kappa(u)\,a_\beta[1-q_k(a_\beta u)]\,du\ge 0$.
Bounding $\kappa(u)\le r^{-\alpha}$ yields the upper bound $a(r)\int_0^{\widetilde\mu_r}[1-q_k(x)]\,dx$, which equals $a(r)\,\mathbb{E}[(\widetilde N_r-k)^+]$ because $\frac{d}{d\mu}\mathbb{E}[(N_\mu-k)^+]=1-q_k(\mu)$ for $N_\mu\sim\mathrm{Poisson}(\mu)$.
\noindent\hfill\IEEEQED

\subsection{Proof of Proposition~\ref{prop:selfcons}}\label{app:proof_prop2}

Write $s\equiv s_K(r;\beta)$, $a\equiv a(r)$, $b_\infty\equiv b_\infty(r)$, and $\rho\equiv\rho(r;\beta)$, and let primes denote derivatives with respect to $\beta$.
The right-hand side of~\eqref{eq:effSNR_saturated} equals $Wf(\beta)/\ln 2$ with $f(\beta):=(1-\beta)\ln(1+\rho)$, and~\eqref{eq:jensen_bound} reads $\ln(1+\rho)=\mathbb{E}[\ell_\eta]$, where $\eta=H_{x_0}$ and $\ell_\eta:=\ln(1+a\eta+\bar G b_\infty+(1-\bar G)s)-\ln(1+\bar G b_\infty-\bar G s)$.
By Lemma~\ref{lem:structure}, $0<s'\le s'|_{\beta=0}=b_\infty$, $s''<0$, and $s\le b_\infty\beta$.
Let $\theta_1:=(1-\bar G)/(1+a\eta+\bar G b_\infty+(1-\bar G)s)\ge 0$ and $\theta_2:=\bar G/(1+\bar G b_\infty-\bar G s)\ge 0$, so that $d\ell_\eta/ds=\theta_1+\theta_2>0$ and $d^2\ell_\eta/ds^2=\theta_2^2-\theta_1^2$.
Then $f_\eta(\beta):=(1-\beta)\,\ell_\eta$ satisfies
\begin{align*}
    f_\eta''(\beta)&=-2(\theta_1+\theta_2)s'+(1-\beta)(\theta_1+\theta_2)s''\\
    &\quad+(1-\beta)(\theta_2^2-\theta_1^2)(s')^2\\
    &\le -s'\bigl[2\theta_1+\theta_2\bigl(2-(1-\beta)\,\theta_2\,s'\bigr)\bigr]<0
\end{align*}
for every $\eta\ge 0$, since $(1-\beta)\,\theta_2\,s'\le(1-\beta)\bar G b_\infty/(1+\bar G b_\infty(1-\beta))<1$.
Since $f=\mathbb{E}[f_\eta]$, $f''<0$, which proves (a).

Let $F(\beta):=(1-\beta)\rho'-(1+\rho)\ln(1+\rho)=(1+\rho)f'(\beta)$.
Since $f'$ is strictly decreasing and $f'(1)<0$, $f$ has a unique maximizer $\beta^{\diamond}(r)\in(0,1)$ if $f'(0)>0$, which is~\eqref{eq:interior_cond} as $\beta_0\to 0$, and is decreasing on $[0,1]$ otherwise.
Hence, $F(\beta_0)>0$ for $\beta_0<\beta^{\diamond}(r)$ and $F(\beta_0)<0$ for $\beta_0>\beta^{\diamond}(r)$.
For $\beta_0\in(0,1)$, let $z_0:=1+\rho(r;\beta_0)=1+a_{\mathrm{eff}}+b_{\mathrm{eff}}\beta_0$, so that $\mathcal{B}=z_0+(1-\beta_0)\,b_{\mathrm{eff}}$ in~\eqref{eq:Aeq} and $F(\beta_0)=(1-\beta_0)\,b_{\mathrm{eff}}-z_0\ln z_0=\mathcal{B}-h(z_0)$, where $h(z):=z\ln(ez)$.
The function $h$ is strictly increasing on $z\ge 1$ with $h(1)=1$, and $\mathcal{B}>z_0>1$, so that $z^{\star}$ in~\eqref{eq:zstar} satisfies $z^{\star}>1$ and $h(z^{\star})=\mathcal{B}$.
Therefore, $F(\beta_0)>0$ if and only if $z_0<z^{\star}$, i.e., if and only if $\beta_0$ is smaller than the right-hand side of~\eqref{eq:beta_diamond}.
The same argument with the reversed inequality and with equality proves (c) and (b).
\noindent\hfill\IEEEQED
\end{revblock}

\bibliographystyle{IEEEtran}
\bibliography{reference}

@techreport{3gpp38811,
  author       = {{3GPP}},
  title        = {{Study on New Radio (NR) to Support Non-Terrestrial Networks}},
  institution  = {3rd Generation Partnership Project (3GPP)},
  number       = {TR 38.811, V15.4.0},
  year         = {2020},
  month        = sep
}

@techreport{3gpp38821,
  author       = {{3GPP}},
  title        = {{Solutions for {NR} to Support Non-Terrestrial Networks ({NTN})}},
  institution  = {3rd Generation Partnership Project (3GPP)},
  number       = {TR 38.821, V16.2.0},
  year         = {2023},
  month        = mar
}

@techreport{3gpp38211,
  author       = {{3GPP}},
  title        = {{{NR}; Physical Channels and Modulation}},
  institution  = {3rd Generation Partnership Project (3GPP)},
  number       = {TS 38.211, Rel. 17, V17.5.0},
  year         = {2023},
  month        = jun
}

@article{lin2021standards,
  author       = {Lin, Xingqin and Rommer, Stefan and Euler, Sebastian
                  and Yavuz, Emre A. and Karlsson, Robert S.},
  title        = {{{5G} from Space: An Overview of {3GPP} Non-Terrestrial Networks}},
  journal      = {IEEE Commun. Standards Mag.},
  volume       = {5},
  number       = {4},
  pages        = {147--153},
  year         = {2021},
  month        = dec
}

@article{rinaldi2020survey,
  author       = {Rinaldi, Federica and Maattanen, Helka-Liina and 
                  Torsner, Johan and Pizzi, Sara and Andreev, Sergey 
                  and Iera, Antonio and Koucheryavy, Yevgeni and 
                  Araniti, Giuseppe},
  title        = {{Non-Terrestrial Networks in {5G} \& Beyond: A Survey}},
  journal      = {IEEE Access},
  volume       = {8},
  pages        = {165178--165200},
  year         = {2020}
}

@ARTICLE{lee2026tdd,
  author={Lee, Hyunwoo and Roberts, Ian P. and Heo, Jehyun and Son, Joohyun and Kim, Hanwoong and Lee, Yunseo and Hong, Daesik},
  journal={IEEE Commun. Mag.}, 
  title={{Can TDD Be Employed in LEO SatCom Systems? Challenges and Potential Approaches}}, 
  year={2026},
  volume={},
  number={},
  pages={1-8},
  doi={10.1109/MCOM.001.2500376}}

@article{talgat2020nearest,
  author       = {Talgat, Anna and Kishk, Mustafa A. and Alouini, Mohamed-Slim},
  title        = {{Nearest Neighbor and Contact Distance Distribution 
                  for Binomial Point Process on Spherical Surfaces}},
  journal      = {IEEE Commun. Lett.},
  volume       = {24},
  number       = {12},
  pages        = {2659--2663},
  year         = {2020},
  month        = dec
}

@article{okati2020downlink,
  author       = {Okati, Niloofar and Riihonen, Taneli and Korpi, Dani 
                  and Angervuori, Ilari and Wichman, Risto},
  title        = {{Downlink Coverage and Rate Analysis of Low {Earth} 
                  Orbit Satellite Constellations Using Stochastic Geometry}},
  journal      = {IEEE Trans. Commun.},
  volume       = {68},
  number       = {8},
  pages        = {5120--5134},
  year         = {2020},
  month        = aug
}

@article{okati2022nonhomogeneous,
  author       = {Okati, Niloofar and Riihonen, Taneli},
  title        = {{Nonhomogeneous Stochastic Geometry Analysis of Massive 
                  {LEO} Communication Constellations}},
  journal      = {IEEE Trans. Commun.},
  volume       = {70},
  number       = {3},
  pages        = {1848--1860},
  year         = {2022},
  month        = mar
}

@article{park2023tractable,
  author       = {Park, Jeonghun and Choi, Jinseok and Lee, Namyoon},
  title        = {{A Tractable Approach to Coverage Analysis in Downlink 
                  Satellite Networks}},
  journal      = {IEEE Trans. Wireless Commun.},
  volume       = {22},
  number       = {2},
  pages        = {793--807},
  year         = {2023},
  month        = feb
}

@article{jung2022shadowed,
  author       = {Jung, Dong-Hyun and Ryu, Joon-Gyu and Byun, Woo-Jin 
                  and Choi, Junil},
  title        = {{Performance Analysis of Satellite Communication System 
                  Under the Shadowed-{Rician} Fading: A Stochastic 
                  Geometry Approach}},
  journal      = {IEEE Trans. Commun.},
  volume       = {70},
  number       = {4},
  pages        = {2707--2721},
  year         = {2022},
  month        = apr
}

@article{wang2022evaluating,
  author       = {Wang, Ruibo and Kishk, Mustafa A. and Alouini, Mohamed-Slim},
  title        = {{Evaluating the Accuracy of Stochastic Geometry Based 
                  Models for {LEO} Satellite Networks Analysis}},
  journal      = {IEEE Commun. Lett.},
  volume       = {26},
  number       = {10},
  pages        = {2440--2444},
  year         = {2022},
  month        = oct
}

@article{choi2025cox,
  author       = {Choi, Chang-Sik and Baccelli, Fran\c{c}ois},
  title        = {{A Novel Analytical Model for {LEO} and {MEO} Satellite 
                  Networks Based on {Cox} Point Processes}},
  journal      = {IEEE Trans. Commun.},
  volume       = {73},
  number       = {4},
  pages        = {2265--2279},
  year         = {2025},
  month        = apr
}

@ARTICLE{lee2024coverage,
  author={Lee, Junse and Noh, Song and Jung, Sooyeob and Lee, Namyoon},
  journal={IEEE Access}, 
  title={{Coverage Analysis of LEO Satellite Downlink Networks: Orbital Geometry Dependent Approach}}, 
  year={2024},
  volume={12},
  number={},
  pages={196939-196953},
  doi={10.1109/ACCESS.2024.3522377}}

@article{lee2015spectral,
  author       = {Lee, Namyoon and Morales-Jim{\'e}nez, David and 
                  Lozano, Angel and Heath Jr., Robert W.},
  title        = {{Spectral Efficiency of Dynamic Coordinated Beamforming: 
                  A Stochastic Geometry Approach}},
  journal      = {IEEE Trans. Wireless Commun.},
  volume       = {14},
  number       = {1},
  pages        = {230--241},
  year         = {2015},
  month        = jan
}

@ARTICLE{kim2024coverage,
  author={Kim, Daeun and Park, Jeonghun and Lee, Namyoon},
  journal={IEEE Trans. Wireless Commun.}, 
  title={{Coverage Analysis of Dynamic Coordinated Beamforming for LEO Satellite Downlink Networks}}, 
  year={2024},
  volume={23},
  number={9},
  pages={12239-12255},
  doi={10.1109/TWC.2024.3389101}}

@ARTICLE{lee2025clustered,
  author={Lee, Miyeon and Kim, Sucheol and Kim, Minje and Jung, Dong-Hyun and Choi, Junil},
  journal={IEEE Trans. Commun.}, 
  title={{Analyzing Downlink Coverage in Clustered Low Earth Orbit Satellite Constellations: A Stochastic Geometry Approach}}, 
  year={2025},
  volume={73},
  number={11},
  pages={12174-12188},
  doi={10.1109/TCOMM.2025.3562517}}

@article{zhang2024multisatellite,
  author       = {Zhang, Xinran and Sun, Shu and Tao, Meixia and 
                  Huang, Qingjiang and Tang, Xiaohu},
  title        = {{Multi-Satellite Cooperative Networks: Joint Hybrid 
                  Beamforming and User Scheduling Design}},
  journal      = {IEEE Trans. Wireless Commun.},
  volume       = {23},
  number       = {7},
  pages        = {7938--7952},
  year         = {2024},
  month        = jul
}

@ARTICLE{yim2025spacetime,
  author={Yim, Jungbin and Choi, Jinseok and Park, Jeonghun and Roberts, Ian P. and Lee, Namyoon},
  journal={IEEE Trans. Wireless Commun.}, 
  title={{Space-Time Beamforming for LEO Satellite Communications: Enabling Extremely Narrow Beams}}, 
  year={2026},
  volume={25},
  number={},
  pages={12725-12739},
  doi={10.1109/TWC.2026.3663626}}

@ARTICLE{ru2025follower,
  author={Ru, Juanjuan and Wang, Ruibo and Alouini, Mohamed-Slim},
  journal={IEEE Trans. Wireless Commun.}, 
  title={{Coverage and Rate Analysis of Follower-Based LEO Satellite Networks: A Stochastic Geometry Approach}}, 
  year={2026},
  volume={25},
  number={},
  pages={12662-12675},
  doi={10.1109/TWC.2026.3666549}}

@article{lee2026timing,
  author  = {H. Lee and I. Hwang and D. Hong},
  title   = {Timing-Aware Satellite Association for Multi-{LEO} Direct-to-Handset Communications},
  journal = {arXiv preprint arXiv:2603.03729},
  year    = {2026}
}

@inproceedings{kotzsch2010interference,
  author       = {Kotzsch, Vincent and Fettweis, Gerhard P.},
  title        = {{Interference Analysis in Time and Frequency 
                  Asynchronous Network {MIMO} {OFDM} Systems}},
  booktitle    = {Proc. IEEE Wireless Commun. Netw. Conf. (WCNC)},
  pages        = {1--6},
  year         = {2010},
  month        = apr
}

@INPROCEEDINGS{kotzsch2010timing,
  author={Kotzsch, Vincent and Jandura, Carsten and Rave, Wolfgang and Fettweis, Gerhard},
  booktitle={Proc. Int. ITG Workshop Smart Antennas (WSA)}, 
  title={{On timing constraints and OFDM parameter design for cooperating basestations}}, 
  year={2010},
  volume={},
  number={},
  pages={169-176},
  doi={10.1109/WSA.2010.5456450}}

@ARTICLE{xin2025hybrid,
  author={Xin, Pengzhe and Cao, Yang and Wu, Yue and Wang, Xiangyang and Wang, Dongming and Zhu, Pengcheng and You, Xiaohu and Wang, Jiangzhou},
  journal={IEEE Trans. Commun.}, 
  title={{Hybrid Precoding With Per-Beam Timing Advance for Asynchronous Scalable Cell-Free mmWave Massive MIMO-OFDM Systems}}, 
  year={2026},
  volume={74},
  number={},
  pages={628-644},
  doi={10.1109/TCOMM.2025.3624161}}

@article{zheng2023asynchronous,
  author       = {Zheng, Jiakang and Zhang, Jiayi and Cheng, Julian 
                  and Leung, Victor C. M. and Ng, Derrick Wing Kwan 
                  and Ai, Bo},
  title        = {{Asynchronous Cell-Free Massive {MIMO} with Rate-Splitting}},
  journal      = {IEEE J. Sel. Areas Commun.},
  volume       = {41},
  number       = {5},
  pages        = {1366--1382},
  year         = {2023},
  month        = may
}

@article{vandebeek1997ml,
  author       = {van de Beek, Jan-Jaap and Sandell, Magnus and 
                  B{\"o}rjesson, Per Ola},
  title        = {{{ML} Estimation of Time and Frequency Offset in 
                  {OFDM} Systems}},
  journal      = {IEEE Trans. Signal Process.},
  volume       = {45},
  number       = {7},
  pages        = {1800--1805},
  year         = {1997},
  month        = jul
}

@article{schmidl1997robust,
  author       = {Schmidl, Timothy M. and Cox, Donald C.},
  title        = {{Robust Frequency and Timing Synchronization for {OFDM}}},
  journal      = {IEEE Trans. Commun.},
  volume       = {45},
  number       = {12},
  pages        = {1613--1621},
  year         = {1997},
  month        = dec
}

@article{kodheli2021satellite,
  author       = {Kodheli, Oltjon and Lagunas, Eva and Maturo, Nicola 
                  and Sharma, Shree Krishna and Shankar, Bhavani and 
                  Montoya, Jesus Fabian Mendoza and Duncan, 
                  Juan Carlos Merlano and Spano, Danilo and 
                  Chatzinotas, Symeon and Kisseleff, Steven and 
                  Querol, Jorge and Lei, Lei and Vu, Thang X. and 
                  Goussetis, George},
  title        = {{Satellite Communications in the New Space Era: 
                  A Survey and Future Challenges}},
  journal      = {IEEE Commun. Surveys Tuts.},
  volume       = {23},
  number       = {1},
  pages        = {70--109},
  year         = {2021},
  month        = {1st Quart.}
}

@article{guidotti2019architectures,
  author       = {Guidotti, Alessandro and Vanelli-Coralli, Alessandro 
                  and Conti, Matteo and Andrenacci, Stefano and 
                  Chatzinotas, Symeon and Maturo, Nicola and 
                  Evans, Barry and Awoseyila, Adegbenga and 
                  Ugolini, Alessandro and Foggi, Tommaso and 
                  Gaudio, Lorenzo and Alagha, Nader and Cioni, Stefano},
  title        = {{Architectures and Key Technical Challenges for 
                  {5G} Systems Incorporating Satellites}},
  journal      = {IEEE Trans. Veh. Technol.},
  volume       = {68},
  number       = {3},
  pages        = {2624--2639},
  year         = {2019},
  month        = mar
}

@inproceedings{sultan2022downlink,
  author       = {Sultan, Qasim and Ha, Sangmi and Choi, Sooyong 
                  and Cho, Yong Soo},
  title        = {{Downlink Synchronization in {NR} Non-Terrestrial Networks}},
  booktitle    = {Proc. Int. Conf. Inf. Commun. Technol. Converg. (ICTC)},
  pages        = {1351--1353},
  year         = {2022},
  address      = {Jeju Island, Republic of Korea},
  month        = oct
}

@article{gilpelaez1951,
  author  = {Gil-Pelaez, J.},
  title   = {{Note on the inversion theorem}},
  journal = {Biometrika},
  volume  = {38},
  number  = {3--4},
  pages   = {481--482},
  year    = {1951}
}

@article{hamdi2010useful,
  author  = {Hamdi, Khairi Ashour},
  title   = {{A useful lemma for capacity analysis of fading interference channels}},
  journal = {IEEE Trans. Commun.},
  volume  = {58},
  number  = {2},
  pages   = {411--416},
  year    = {2010},
  month   = feb
}

@article{corless1996lambert,
  author  = {Corless, R. M. and Gonnet, G. H. and Hare, D. E. G. and Jeffrey, D. J. and Knuth, D. E.},
  title   = {{On the {Lambert} {W} function}},
  journal = {Adv. Comput. Math.},
  volume  = {5},
  number  = {1},
  pages   = {329--359},
  year    = {1996}
}

@ARTICLE{chen2024asynchronous,
  author={Chen, Xin and Luo, Zhiyong},
  journal={IEEE Trans. Wireless Commun.}, 
  title={{Asynchronous Interference Mitigation for LEO Multi-Satellite Cooperative Systems}}, 
  year={2024},
  volume={23},
  number={10},
  pages={14956-14971},
  doi={10.1109/TWC.2024.3422101}}

@ARTICLE{xu2024distributed,
  author={Xu, Zhuoao and Chen, Gaojie and Fernandez, Ryan and Gao, Yue and Tafazolli, Rahim},
  journal={IEEE Trans. Veh. Technol.}, 
  title={{Enhancement of Direct {LEO} Satellite-to-Smartphone Communications by Distributed Beamforming}}, 
  year={2024},
  volume={73},
  number={8},
  pages={11543-11555},
  doi={10.1109/TVT.2024.3379017}
}

@ARTICLE{tanbourgi2014tractable,
  author={Tanbourgi, Ralph and Singh, Sarabjot and Andrews, Jeffrey G. and Jondral, Friedrich K.},
  journal={IEEE Trans. Wireless Commun.}, 
  title={{A Tractable Model for Noncoherent Joint-Transmission Base Station Cooperation}}, 
  year={2014},
  volume={13},
  number={9},
  pages={4959-4973},
  doi={10.1109/TWC.2014.2340860}}

@ARTICLE{Wang26_JSAC,
  author  = {Wang, Yafei and Ha, Vu Nguyen and Ntontin, Konstantinos and Yan, Hong and Wang, Wenjin and Chatzinotas, Symeon and Ottersten, Bj{\"o}rn},
  journal = {IEEE J. Sel. Areas Commun.},
  title   = {{Statistical CSI-Based Distributed Precoding Design for OFDM-Cooperative Multi-Satellite Systems}},
  volume  = {44},
  pages   = {3219--3236},
  year    = {2026}}

@misc{Zhu26_arXiv,
  author = {Zhu, Yiming and Wang, Yafei and Amatetti, Carla and Vanelli-Coralli, Alessandro and Wang, Wenjin and Ding, Rui and Chatzinotas, Symeon and Ottersten, Bj{\"o}rn},
  title  = {{Toward Multi-Satellite Cooperative Transmission: A Joint Framework for CSI Acquisition, Feedback, and Phase Synchronization}},
  year   = {2026},
  note   = {arXiv:2603.28195}}

@ARTICLE{Zhang08_TWC,
  author  = {Zhang, Hongyuan and Mehta, Neelesh B. and Molisch, Andreas F. and Zhang, Jin and Dai, Huaiyu},
  journal = {IEEE Trans. Wireless Commun.},
  title   = {{Asynchronous Interference Mitigation in Cooperative Base Station Systems}},
  year    = {2008},
  volume  = {7},
  number  = {1},
  pages   = {155-165}}

@ARTICLE{Hamza18_TWC,
  author  = {Hamza, A. M. and Mark, Jon W. and Sourour, Essam A.},
  journal = {IEEE Trans. Wireless Commun.},
  title   = {{Interference Analysis and Mitigation for Time-Asynchronous OFDM CoMP Systems}},
  year    = {2018},
  volume  = {17},
  number  = {7},
  pages   = {4780-4791}}

@ARTICLE{TCOM95_CFO,
  author  = {Pollet, Thierry and Van Bladel, Mark and Moeneclaey, Marc},
  journal = {IEEE Trans. Commun.},
  title   = {{BER Sensitivity of OFDM Systems to Carrier Frequency Offset and Wiener Phase Noise}},
  year    = {1995},
  volume  = {43},
  number  = {2/3/4},
  pages   = {191-193},
  doi     = {10.1109/26.380034}}

@article{abdelsadek2023broadband,
  author  = {Abdelsadek, Mohammed Y. and Karabulut-Kurt, Gunes and Yanikomeroglu, Halim and Hu, Peng and Lamontagne, Guillaume and Ahmed, Khaled},
  title   = {{Broadband Connectivity for Handheld Devices via {LEO} Satellites: Is Distributed Massive {MIMO} the Answer?}},
  journal = {IEEE Open J. Commun. Soc.},
  volume  = {4},
  pages   = {713--726},
  year    = {2023}}

@techreport{3gpp38133,
  author       = {{3GPP}},
  title        = {{NR; Requirements for Support of Radio Resource Management}},
  institution  = {3rd Generation Partnership Project (3GPP)},
  number       = {TS 38.133, V18.7.0},
  year         = {2024}}

@article{speth1999optimum,
  author  = {Speth, Michael and Fechtel, Stefan A. and Fock, Gunnar and Meyr, Heinrich},
  title   = {{Optimum Receiver Design for Wireless Broad-Band Systems Using {OFDM}---Part {I}}},
  journal = {IEEE Trans. Commun.},
  volume  = {47},
  number  = {11},
  pages   = {1668--1677},
  year    = {1999},
  month   = nov}

@inproceedings{hadani2017otfs,
  author    = {Hadani, R. and Rakib, S. and Tsatsanis, M. and Monk, A. and Goldsmith, A. J. and Molisch, A. F. and Calderbank, R.},
  title     = {{Orthogonal Time Frequency Space Modulation}},
  booktitle = {Proc. IEEE Wireless Commun. Netw. Conf. (WCNC)},
  pages     = {1--6},
  year      = {2017},
  month     = mar}

@ARTICLE{yun2026stab,
  author  = {Yun, Hyeongtak and Kim, Seyong and Park, Jeonghun},
  journal = {IEEE Trans. Wireless Commun.},
  title   = {{Space-Time Adaptive Beamforming for Satellite Communications: Harnessing Doppler as New Signaling Dimensions}},
  volume  = {25},
  pages   = {24956--24971},
  year    = {2026}}

@ARTICLE{lee2026beamtracking,
  author  = {Lee, Yunseo and Lee, Hyunwoo and Hong, Daesik},
  journal = {IEEE Trans. Veh. Technol.},
  title   = {{Dynamic Beam Tracking for LEO Satellite Communication Systems}},
  volume  = {75},
  number  = {5},
  pages   = {8741--8746},
  month   = may,
  year    = {2026}}

\end{document}